\documentclass[reprint,amsmath,amssymb,aps,prx,floatfix,nofootinbib,longbibliography]{revtex4-2}
\usepackage{mathtools,bm,amsthm}
\usepackage{booktabs,tabularx}
\usepackage{graphicx}
\usepackage{hyperref}
\hypersetup{pdftitle={Sequence Dependence in the Partial Distillation of Graph States},
 pdfauthor={Mingyuan Wang},
 pdfsubject={Selecting the order of stabilizer checks for partial distillation of graph states with PairMoment},
 pdfkeywords={graph state purification, multipartite entanglement distillation, partial distillation, stabilizer checks, sequence dependence, sequence selection, postselection, PairMoment}}
\newtheorem{proposition}{Proposition}

\newcommand{\panelref}[2]{\hyperref[#1]{\ref*{#1}(#2)}}
\newcommand{\xor}{\oplus}
\newcommand{\Fzero}{F_0}
\newcommand{\Faux}{F_{\mathrm{aux}}}
\newcommand{\Fcond}{F_{\mathrm{cond}}}
\newcommand{\Pacc}{P_{\mathrm{acc}}}

\begin{document}
\title{Sequence Dependence in the \mbox{Partial Distillation} of Graph States}
\author{Mingyuan Wang}
\email{mingyuanwang@umass.edu}
\affiliation{Department of Physics, University of Massachusetts Amherst,
Amherst, Massachusetts 01003-9337, USA}
\begin{abstract}
Conventional graph state purification consumes multiple copies
of the target. For large graphs, even a second copy can be
difficult to prepare and distribute with sufficient fidelity.
We use the term \emph{\mbox{partial distillation}} for protocols
that purify a single target with auxiliary states on small
subgraphs. An auxiliary state on a vertex and its neighbors
lets us check that vertex's stabilizer generator.
Although the generators commute, reordering the checks can
turn a fidelity loss into a gain. Even ideal circuits can
transfer auxiliary-state errors after the last opportunity
to detect them.
Checking $n$ generators once each gives $n!$ sequences.
Greedily maximizing immediate fidelity avoids exhaustive
search but can eliminate every purifying sequence. Fidelity
alone cannot reveal which errors remain detectable.
To guide sequence selection, we develop PairMoment, a reduced
model that uses pairwise stabilizer correlations to predict
how postselection changes error probabilities.
It reduces storage per candidate state from
$2^n$ graph-basis coefficients to $O(n^2)$ moments.
Exhaustive comparisons confirm that PairMoment achieves
near-optimal output fidelity across graph topologies and
noise levels.
In our resource comparison, PairMoment yields higher mean fidelity
than random selection while using fewer auxiliary qubits per
accepted output on average.
On larger graphs, our sequences raise the target fidelity even
when every randomly sampled sequence lowers it.
Check order thus provides an additional degree of freedom in
protocol design.
\end{abstract}
\maketitle

\section{Introduction}
\label{sec:introduction}

Graph states are a resource for measurement-based quantum
computation~\cite{raussendorf2001,raussendorf2003} and
all-photonic quantum repeaters~\cite{azuma2015,buterakos2017}.
Multipartite entanglement purification allows the parties
to use additional copies of a noisy graph state to detect
errors in the copy they wish to keep~\cite{dur2003,aschauer2005}.
As the graph grows, preparing and distributing enough
copies becomes increasingly demanding. Even at a fixed
error rate per qubit, errors can accumulate across the
graph and reduce the fidelity of each copy below the
threshold for a given purification protocol~\cite{aschauer2005}.

The parties can instead purify a single copy of a large
graph state by checking one neighborhood at a time.
Each check requires a fresh auxiliary state shared only
among the parties in that neighborhood.
We call this approach to graph state purification
\emph{\mbox{partial distillation}}. For each vertex of the
target graph, we choose the star formed by the edges
joining that vertex to its neighbors. On graphs of
bounded degree, these subgraphs remain small as the
target grows. Checking each such subgraph tests a single
stabilizer generator of the full graph state, the one
associated with the center of the star.

We show that changing the order of stabilizer checks can
determine whether \mbox{partial distillation}
improves the fidelity of a graph state. We fix the input
state, the auxiliary states and the noisy circuits.
A complete pass consists of a \emph{sequence} of checks,
one for each stabilizer generator. The parties retain
the target only if all checks pass. Even when most sequences
lower the fidelity of the accepted targets, a suitable
sequence can raise it without adding any quantum operations
to the pass. A central contribution of this work is
PairMoment, a reduced model for finding such sequences
on graphs too large for exhaustive search.

To see what makes one sequence more effective than
another, we first consider a single error.
Although the stabilizer generators commute, the circuits
used to check them can disturb the target. A noisy gate
can introduce an error, and even a perfect gate can
transfer one from the auxiliary state. A later check may
reveal the error. If the parties have already performed
that check, they lose this opportunity. We use this
observation to derive a general rule for ordering the
checks under weak local noise.

At finite noise, sequences that are equally good to
leading order can yield different output fidelities.
Finding the optimal sequence is particularly challenging
for large graph states. The number of sequences grows
factorially with the number of qubits, and tracking the
full graph-basis distribution along even one sequence
requires exponential storage.

One way to limit the search is to look ahead only a few
checks. \mbox{Stloukalova} et al.~\cite{stloukalova2026} use
this approach in localized entanglement purification.
Their greedy strategy selects the auxiliary state
that maximizes the target fidelity after the next check.
We show that even when the target state is known exactly,
maximizing the fidelity at a single step can rule out every
sequence that would improve it over a complete pass.

\begin{figure*}[t]
 \centering
 \includegraphics[width=.99\textwidth]{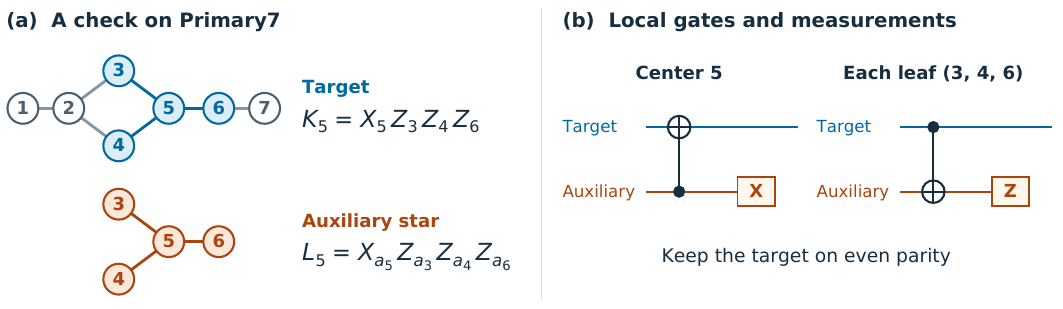}
 \caption{One step of \mbox{partial distillation} on the
 seven-vertex graph Primary7.
 \textbf{(a)} The auxiliary state is a four-qubit star graph state
 centered at site 5. Its generator $L_5$ acts at the same sites
 as the target generator $K_5$, with auxiliary qubit $a_i$ at
 site $i$. \textbf{(b)} For ideal operations, the product of the four
 outcomes gives the sign of $K_5L_5$ before the CNOTs.}
 \label{fig:check}
\end{figure*}

The current fidelity alone does not tell us which errors
the remaining checks can detect. When two errors tend
to occur together, rejecting targets with one error can
make the other less likely among those that pass.
Through postselection, a check can thus change the error
distribution even at sites it leaves untouched. We use
pair moments to describe these correlations between
stabilizer signs. With only quadratic storage per
candidate, PairMoment allows us to follow several
competing sequences and estimate how their fidelities
evolve under subsequent checks. A sequence with a
lower intermediate fidelity can therefore remain under
consideration and ultimately yield a higher output
fidelity.

Where we can establish the global optimum by exhaustive
search, PairMoment finds near-optimal sequences across
graph topologies and noise parameters. Averaging over
settings where all strategies purify the target, we
obtain higher output fidelity and use fewer auxiliary
qubits per accepted output with PairMoment than with
uniform random selection. On larger graphs,
independent simulations show that the sequences selected
with PairMoment improve the target fidelity even when
every randomly sampled sequence lowers it.

Section~\ref{sec:model} describes the protocol and
Sec.~\ref{sec:structure} explains the physical origin of
the order dependence. We derive PairMoment in
Sec.~\ref{sec:pair} and compare the fidelity and auxiliary
qubit cost of different selection strategies in
Sec.~\ref{sec:results}. Section~\ref{sec:discussion}
discusses the implications for protocol design.

\section{\mbox{Partial distillation} of~graph~states}
\label{sec:model}
\label{sec:graph-inputs}

In a conventional recurrence protocol for graph states,
the parties consume one copy to extract information about
errors on another~\cite{dur2003,aschauer2005}. For large
graphs, repeatedly preparing and distributing complete
copies can be prohibitively expensive. Even when enough
copies are available, their fidelity at a fixed error rate
per qubit can decrease with the size of the graph and fall
below the threshold for the protocol~\cite{aschauer2005}.

We call the following approach \emph{\mbox{partial distillation}}.
The parties check one stabilizer generator at a time on
the same target. Each check consumes a fresh auxiliary
state shared only among the sites on which that generator
acts. The word \emph{partial} refers to the scope of each
check. By combining these checks, the parties can use
entanglement shared within small groups to improve the
fidelity of the entire graph state.
A related protocol uses auxiliary graph states to check
the generators of one color class at a time~\cite{kruszynska2006}.
For photonic graph states, L\"obl et al.~\cite{lobl2026}
show that the order in which the color classes are
purified can affect the output fidelity.

In \mbox{partial distillation}, we choose the order of
the individual stabilizer checks. We first show how to check
a single generator with an auxiliary state on a star graph
and how this check can change the target. We then show that the order
of the checks alone can determine whether a complete
pass improves the fidelity.

\subsection{Replacing full copies with star graph states}
\label{sec:check-protocol}
To see why a star graph state suffices to check a
stabilizer generator, consider a simple graph $G=(V,E)$
on $n$ vertices. Write $N_G(v)$ for the $d_v$ neighbors
of $v$. The generator
\begin{equation}
 K_v=X_v\prod_{u\in N_G(v)}Z_u
 \label{eq:graph-generators}
\end{equation}
acts on just $m_v=d_v+1$ sites. For the auxiliary state
we choose a star graph centered at $v$ with leaves
$N_G(v)$. Its center generator $L_v$ has the same
pattern of Pauli operators [Fig.~\panelref{fig:check}{a}].
Edges between neighbors of $v$ do not enter $K_v$, so
the star suffices even when those neighbors form a
clique. For $d_v=1$, the auxiliary state is a Bell pair
up to a local change of basis. The parties can prepare
one star at a time.
The largest has $\Delta(G)+1$ qubits, where $\Delta(G)$
is the maximum degree.

The graph state $|G\rangle$ is the common $+1$ eigenstate of
these generators~\cite{hein2004}. We label a graph-basis state
by the signs of their eigenvalues,
\begin{equation}
 |G,\bm s\rangle=\prod_i Z_i^{s_i}|G\rangle,\qquad
 K_v|G,\bm s\rangle=(-1)^{s_v}|G,\bm s\rangle .
 \label{eq:graph-labels}
\end{equation}
We take graph-diagonal states throughout. For the target,
\begin{equation}
 \rho_G=\sum_{\bm s}p(\bm s)|G,\bm s\rangle\langle G,\bm s|,
 \qquad F=p(\bm 0).
 \label{eq:graph-diagonal-state}
\end{equation}

To check $s_v$, the parties in
$N_G[v]=N_G(v)\cup\{v\}$ share a fresh auxiliary state.
At each site $u$, a local CNOT couples the target qubit
to its auxiliary partner $a_u$. The auxiliary qubit
controls the CNOT at the center, and the target-state
qubit controls the CNOT at each leaf,
\begin{equation}
 U_v=\operatorname{CNOT}_{a_v\to v}
       \prod_{u\in N_G(v)}\operatorname{CNOT}_{u\to a_u}.
 \label{eq:check-circuit}
\end{equation}
The parties measure $X$ at the auxiliary center and $Z$
on each leaf [Fig.~\panelref{fig:check}{b}]. They communicate
their outcomes classically and retain the target on even
parity. A failed check ends the attempt.

The center and leaves of the star play different roles.
For an auxiliary graph-basis label $\bm b$ and perfect local
operations the test accepts if
\begin{equation}
 s_v=b_v .
 \label{eq:ideal-acceptance}
\end{equation}
The leaf labels determine which target signs flip,
\begin{equation}
 \bm s'=\bm s\xor\tau_v(\bm b),\qquad
 [\tau_v(\bm b)]_i=
 \begin{cases}b_i,&i\in N_G(v),\\0,&\text{otherwise}.\end{cases}
 \label{eq:ideal-check-map}
\end{equation}
Here $\xor$ denotes addition modulo two. Even when the
auxiliary state has the correct center sign, the check can
pass on an ideal target and still flip several neighboring signs.
Appendix~\ref{app:physical-channel} derives both relations.

Goyal et al.~\cite{goyal2006} use small GHZ states for
local error correction in their bandaid protocol and
account for the order of these operations in their noise
analysis. The postselected single-generator check used
here also appears in the localized entanglement purification protocol of
Stloukalova et al.~\cite{stloukalova2026}.

\subsection{A complete pass and its output fidelity}
\label{sec:noisy-transitions}
\label{sec:complete-pass}

The parties can skip checks or repeat them with fresh
auxiliary states. To isolate the effect of order, we define a
complete pass as a sequence $\pi=(v_1,\ldots,v_n)$
that checks each vertex once. All $n!$ sequences use the
same set of auxiliary states and check circuits. Completing
a pass requires $\sum_v m_v=n+2|E|$ auxiliary qubits,
with one CNOT and one measurement per auxiliary qubit.
If a check fails, the parties save the resources for
all remaining checks.

For our main comparison we use an isotropic target and
an independently prepared isotropic auxiliary state for
each check. The target assigns equal weight to all nonzero labels,
\begin{equation}
 p_0(\bm0)=F_0,\qquad p_0(\bm s\ne\bm0)=b
          =\frac{1-F_0}{2^n-1}.
 \label{eq:target-isotropic}
\end{equation}
For check $v$, let $\Faux$ denote the fidelity of the
auxiliary state with respect to the ideal $m_v$-qubit
star graph state. The same prescription applies with
$n$ replaced by $m_v$ and $F_0$ by $\Faux$.

A larger star can disturb more target signs and may
also be harder to prepare. For example, independent
$Z$ errors of probability $r$ per qubit give an auxiliary
fidelity of $(1-r)^{m_v}$. To isolate the effect of star
size on error propagation, we fix $\Faux$ across checks.
Each auxiliary state then has the same probability
$1-\Faux$ of carrying a nonzero label. More generally,
each check can have its own auxiliary fidelity and
preparation noise model, including biased noise.

Each CNOT is followed by isotropic two-qubit noise
with total error probability $p_2$. Each measurement
bit flips with probability $p_m$. These errors are
independent across operations and independent of the
target and auxiliary states. Both rates can vary by site. For
ease of comparison we take each rate to be uniform.

Let $\Pacc(\pi)$ be the probability that all checks
in $\pi$ pass. For $\Pacc(\pi)>0$, the fidelity of
the accepted targets is
\begin{equation}
 \Fcond(\pi)=\Pr(\bm s_{\rm out}=\bm0\mid
                    \text{all checks in }\pi\text{ pass}).
 \label{eq:sequence-objective}
\end{equation}
We seek a sequence that maximizes $\Fcond(\pi)$.
A pass purifies the target if $\Fcond(\pi)>F_0$.

With perfect auxiliary states and ideal local operations, each
check accepts only a positive sign and leaves all signs
unchanged. Only the all-zero input label passes every
check, so every sequence has acceptance probability $F_0$
and gives unit fidelity.

\begin{figure*}[t]
 \centering
 \includegraphics[width=.99\textwidth]{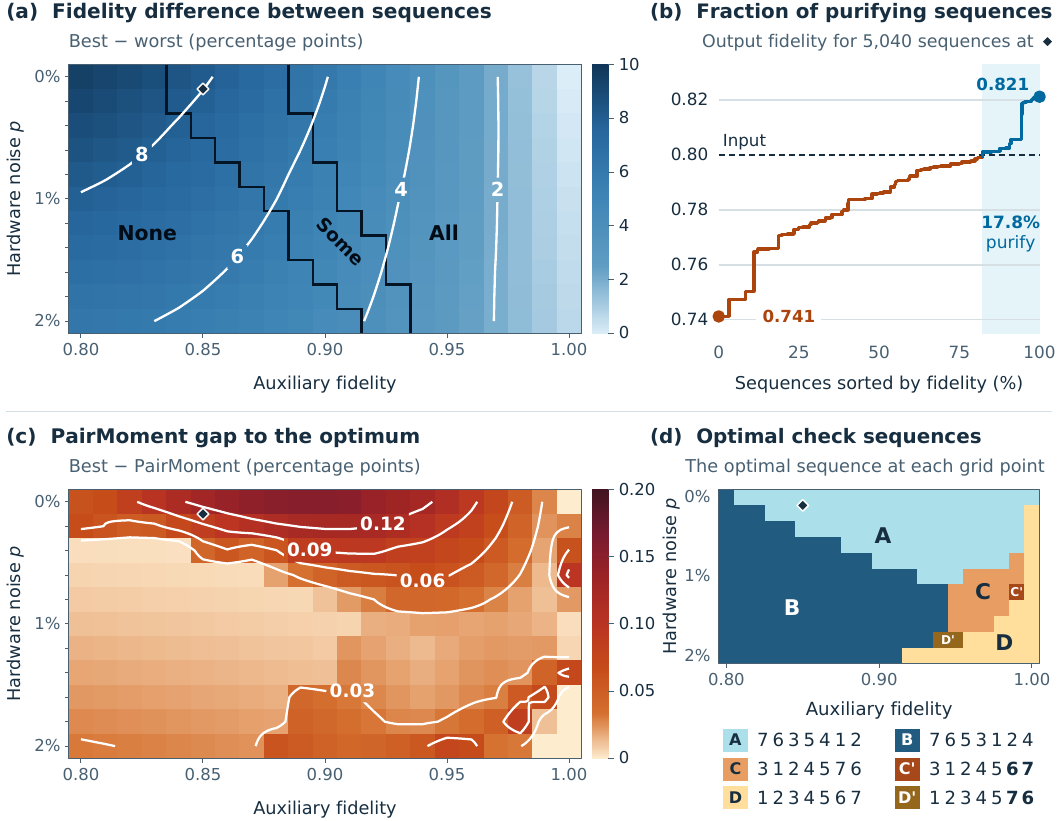}
 \caption{Reordering the same seven checks on Primary7 can change
 the output fidelity by as much as $9.5$ percentage points.
 We use isotropic preparations with initial target fidelity $F_0=0.8$.
 \textbf{(a)} We vary the auxiliary fidelity $\Faux$ and the common
 gate and readout error rate $p$. At each grid point we compute
 the conditional output fidelity of all $7!=5{,}040$ sequences
 using the exact analytical recurrence for the $2^7$ graph-basis
 coefficients.
 Color and white contours show the difference $F_{\max}-F_{\min}$
 between the best and worst sequences. Black lines separate
 regions where none, some or all sequences raise the fidelity above $F_0$.
 \textbf{(b)} At the setting marked by the diamonds
 ($\Faux=0.85$, $p=0.1\%$), the sequences are ranked by output
 fidelity from the worst ($0.741$) to the best ($0.821$).
 Only $17.8\%$ raise the fidelity above $F_0$ (dashed line).
 The rest lower it.
 \textbf{(c)} The search guided by PairMoment finds a near-optimal
 sequence at every grid point. The gap between $F_{\max}$ and the
 exact output fidelity of the selected sequence stays below
 $0.2$ percentage points.
 \textbf{(d)} Which sequence is optimal depends on both $\Faux$ and $p$.
 Each color identifies the optimal sequence found by exhaustive search.
 Exchanging checks 3 and 4 preserves the optimum by reflection symmetry.
 A prime marks a swap of the last two checks, shown in bold.}
 \label{fig:orders}
\end{figure*}

\subsection{Sequence dependence of the output fidelity}
\label{sec:sequence-evidence}
We designed Primary7, the seven-vertex graph in
Fig.~\panelref{fig:check}{a}, to combine a variety of
nontrivial topological features while still allowing us
to enumerate all $7!$ check sequences. The graph has a
cycle and two branches of unequal length. A reflection
exchanges vertices 3 and 4 on the cycle while fixing
every other vertex. Vertices 1 and 7 are both leaves,
but no symmetry of the graph exchanges them. Leaf 1 is
adjacent to the cycle, whereas leaf 7 is two edges away.

We fix the initial target fidelity at $F_0=0.8$ and vary
the auxiliary fidelity $\Faux$ and the common gate and readout
error rate $p=p_2=p_m$. At each grid point, we compute
the conditional output fidelity for every sequence by
analytically propagating all $2^7$ graph-basis coefficients
through the checks (Appendix~\ref{app:exact}).
Over much of the parameter range, the best and worst
sequences of the same seven checks differ in output
fidelity by several percentage points
[Fig.~\panelref{fig:orders}{a}]. The white contours
show that $F_{\max}-F_{\min}$ grows toward the region where both
the auxiliary fidelity and the hardware noise are low.

At fixed $p$, increasing $\Faux$ takes us from a region
where no sequence purifies the target to one where all do.
In the intermediate region between the two black lines,
some sequences raise the target fidelity while others
lower it.

The two extrema alone do not tell us how many sequences
purify the target. Consider, for example, $\Faux=0.85$
and $p=0.1\%$ in this intermediate region [diamond in
Fig.~\panelref{fig:orders}{a}]. Figure~\panelref{fig:orders}{b}
shows the output fidelities of all $7!$ check sequences,
sorted from lowest to highest. Only $17.8\%$ of these
sequences purify the target. A sequence chosen uniformly
at random is therefore far more likely to lower the
fidelity than to raise it.

One optimal sequence at this point is $(7,6,3,5,4,1,2)$,
labeled \textsf{A} in Fig.~\panelref{fig:orders}{d}.
Exchanging checks 3 and 4 preserves the optimum by
reflection symmetry. Exchanging checks 1 and 7 lowers
the output fidelity from $0.821$ to $0.798$, below the
input fidelity of $0.8$. Thus the two sequences have opposite
effects on the fidelity even though the star sizes match
step by step.

An exhaustive search on $n$ vertices compares $n!$
sequences. Even for a single sequence, propagating the
full graph-basis distribution requires $2^n$ probabilities.
To guide the search, we develop PairMoment, a reduced
model that tracks the evolving target state through
the first two moments of its graph-basis label.
On Primary7, the sequences selected using PairMoment
give output fidelities close to the global optimum
across the grid
[Fig.~\panelref{fig:orders}{c}]. Before deriving the
model in Sec.~\ref{sec:pair}, we examine why the output
fidelity depends on the order of the checks.

\begin{figure*}[t]
 \centering
 \includegraphics[width=.99\textwidth]{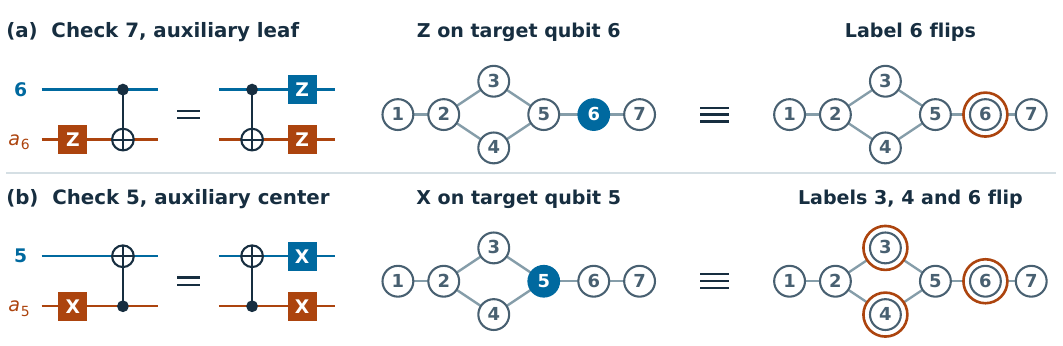}
 \caption{Propagation of an auxiliary-state error through an
 ideal CNOT on Primary7. Each circuit equality shows how a
 single error on the auxiliary qubit (lower wire) propagates
 to both output qubits. The Pauli on
 the auxiliary qubit commutes with the measured observable,
 leaving the parity unchanged. The filled vertex marks the
 error on the retained qubit. Rings mark the signs it flips.
 \textbf{(a)} In check 7, $Z_{a_6}$ propagates from the CNOT
 target to the control. The resulting $Z_6$ flips only the
 sign of $K_6$.
 \textbf{(b)} In check 5, $X_{a_5}$ propagates from the control
 to the CNOT target. Since $K_5$ stabilizes the ideal target
 state, $X_5|G\rangle=Z_3Z_4Z_6|G\rangle$.}
 \label{fig:propagation}
\end{figure*}

\section{Physical origin of the order dependence}
\label{sec:structure}

The stabilizer generators commute, yet exchanging
the two leaf checks on Primary7 can turn a fidelity
gain into a loss. A check can disturb several signs as it
tests one of them. The order determines which of those
signs the parties can still test. We first trace these
disturbances to the hardware and the auxiliary states
and use their detectability to derive ordering rules
in the weak-noise limit. We then examine how accepting
a check changes the errors seen by later checks, even
at sites that the circuit leaves untouched.

\subsection{Hardware errors}
\label{sec:weak-predecessor}

A single CNOT fault can change both the measured parity
and the target state. In our isotropic noise model, a
Pauli error follows each CNOT with probability $p_2$.
All 15 nonidentity two-qubit Pauli operators are equally
likely, including those that act on only one qubit.
The Pauli on the auxiliary qubit reverses the measurement
outcome if it anticommutes with the measured observable.
The Pauli on the target flips the sign of each generator
with which it anticommutes. Each generator has an $X$
at its center and a $Z$ at each neighbor. Thus $Z_i$
flips sign $i$, $X_i$ flips the signs of all neighbors
of $i$, and $Y_i$ does both.

Consider a single fault just after the center CNOT
in check $v$ [Fig.~\ref{fig:check}]. Take an ideal
target and perfect auxiliary states, with all other
operations ideal. A $Z_v$ error flips sign $v$ without
changing the measured parity. The check therefore
passes, and no later check tests this sign again.

An $X_v$ error at the same gate flips all neighboring
signs. The current check again passes, but any later
check of a neighbor detects the error. A joint fault
$X_v Z_{a_v}$ produces exactly the same changes on the
target. Now $Z_{a_v}$ reverses the auxiliary $X$ outcome,
so the parties reject the target immediately.

A fault at a neighboring gate can reach even farther.
In check 5 on Primary7, an $X_6$ error just after
the CNOT flips signs 5 and 7 because both generators
contain $Z_6$. Although the circuit for check 5 never
acts on qubit 7, only a subsequent check at 7 can
reveal this error. In sequence \textsf{A}, check 7
has already passed. Exchanging checks 1 and 7 puts
check 7 after the fault.

A readout error can mask a negative sign without
changing the target. With perfect gates and auxiliary
states, the target label stays fixed throughout the
pass. For each input label the checks then pass
independently, so their acceptance probabilities
multiply in any order. Readout errors alone therefore
leave both the acceptance probability and the
conditional output state independent of the sequence.

\begin{figure*}[t]
 \centering
 \includegraphics[width=.98\textwidth]{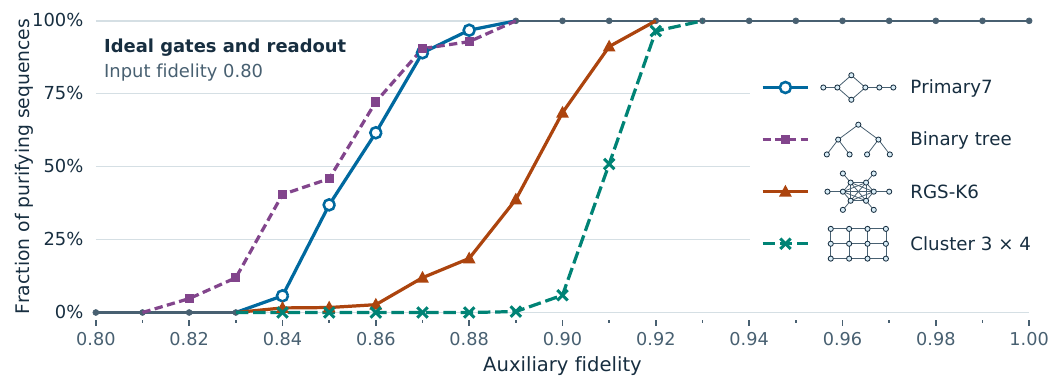}
 \caption{Order dependence with perfect gates and readout
 ($p_2=p_m=0\%$). We vary the common auxiliary fidelity
 $\Faux$ at fixed target fidelity $F_0=0.8$. Both preparations
 are isotropic. Each point gives the fraction of all $n!$
 sequences that raise the conditional fidelity above the input.
 Here $n=7$ for Primary7 and the binary tree and $n=12$ for
 the repeater graph state RGS-$K_6$ and the $3\times4$ cluster.
 Between $0\%$ and $100\%$,
 changing only the order can turn a loss into a gain.
 Gray marks indicate overlapping points at the two extremes.
 Lines guide the eye.}
 \label{fig:share}
\end{figure*}

\subsection{Auxiliary-state preparation}
\label{sec:star-transfer}
Even with perfect gates and readout, the output
fidelity can depend on the order of the checks.
An imperfect auxiliary state can change the target
label without changing the measured parity.
Figure~\ref{fig:propagation} shows how this happens.
At a leaf, the auxiliary qubit is the CNOT target,
so a $Z$ error on it propagates to the retained qubit.
At the center, the auxiliary qubit controls the CNOT
and an $X$ error propagates instead.

Both errors commute with the observable measured
on the auxiliary qubit. The transferred $Z_6$ flips
only sign 6, whereas $X_5$ flips signs 3, 4 and 6.
On an otherwise ideal target, any one of the three
checks can reveal the $X_5$ error if it comes later.
Only check 6 can reveal the $Z_6$ error. Exchanging
the leaves in sequence \textsf{A} delays check 7 until
after check 6. The same exchange that exposed the
gate error $X_6$ now lets the transferred $Z_6$ escape.

The auxiliary fidelity alone does not specify which
errors reach the target. Moving a $Z$ error from a
leaf to the auxiliary center preserves this fidelity
but reverses the measured $X$ outcome. On an ideal
target the parties then reject the state immediately.

Figure~\ref{fig:share} shows the fraction of sequences
that purify the target as we vary $\Faux$ at fixed
$F_0=0.8$ with ideal gates and readout. On each graph
there is an interval of auxiliary fidelities where
some sequences raise the fidelity and others lower it.

\subsection{Error survival and ordering principles}
\label{sec:local-preparation}

For either source of errors, the same criterion
determines whether a single fault goes undetected.
Write $u\prec_\pi v$ if $u$ precedes $v$ and let
$S_v=\{u:u\prec_\pi v\}$. On an ideal target, a single
fault that passes check $v$ and flips a nonempty set
of signs $\mathcal D$ survives the remaining ideal checks
exactly when
\begin{equation}
 \mathcal D\setminus\{v\}\subseteq S_v .
 \label{eq:hyperedge}
\end{equation}
If even one of the affected signs is tested later,
the parties reject the target. A contribution linear
in the fault probability can therefore depend jointly
on several ordering decisions.

The weight of each fault depends on how the parties
prepare the states. For the isotropic preparations
of Sec.~\ref{sec:complete-pass}, we fix $F_0\ge 2^{-n}$
and set
$(1-\Faux,p_2,p_m)=\epsilon(a,g,m)$ with common
nonnegative rates. Write the loss as
$1-\Fcond(\pi)=\epsilon L(\pi)+O(\epsilon^2)$.
A single fault can cancel an input error and leave
other signs wrong. When $F_0<1$ stays fixed as
$\epsilon\to0$, such events can contribute to $L$.

Let $k_v$ count the neighbors of $v$ checked before
$v$. Of the nonzero auxiliary labels, $2^{k_v}-1$
preserve the parity and flip only signs of earlier
neighbors.
All of these errors escape on an ideal target.
A gate fault can also affect signs two edges away,
but the dependence on their positions cancels when
we sum over the entire pass. Even including input
errors, the sequence enters $L$ only through the
counts $k_v$. In particular, for $a>0$ every minimizer
checks each leaf before its neighbor if that neighbor
has degree at least two. Appendices~\ref{app:weak-noise-coefficients}
and~\ref{app:isotropic-ordering} derive the first-order loss
from individual faults and evaluate it for both the isotropic
and local Pauli preparation models.

Now let each target and auxiliary qubit undergo
independent Pauli noise at the same rates during
preparation. As these rates decrease, the target
approaches the ideal state. An input error and a
fault during the pass then occur together only at
second order. Orient each edge toward the later check.
A vertex checked after all its neighbors is a
\emph{sink}. An auxiliary $X$ error at the center
flips all neighboring signs. It leaves an undetected
error precisely at a nonisolated sink. Let $t(\pi)$
count these sinks.

\begin{proposition}[Local preparation errors]
\label{prop:physical}
Let $G$ be connected with $n\ge2$. Independently on
each target and auxiliary qubit, take the probabilities
of $X,Y,Z$ to be
$x\epsilon,y\epsilon,z\epsilon$, respectively. Let
$p_2=g\epsilon$ and $p_m=m\epsilon$, with all rates fixed
and nonnegative. For a fixed graph as $\epsilon\to0$,
\begin{align}
 1-F_0&=n(x+y+z)\epsilon+O(\epsilon^2),\nonumber\\
 1-\Fcond(\pi)&=\epsilon L(\pi)+O(\epsilon^2),\nonumber\\
 L(\pi)&=\underbrace{z|E|+x\,t(\pi)}_{\substack{\text{auxiliary-state}\\\text{preparation}}}
  +\underbrace{\frac{2g}{15}\big[3n+|E|+t(\pi)\big]}_{\text{gate faults}}.
 \label{eq:physical-loss}
\end{align}
Suppose $x+2g/15>0$. Then the sequences minimizing
$L$ are exactly those with one sink. If $G$ is not complete,
no sum of fixed costs for the relative order of each
pair of checks can equal $L(\pi)$ for every $\pi$.
\end{proposition}

\begin{proof}
In Eq.~\eqref{eq:physical-loss}, only the sink count
depends on the sequence.
The last vertex of every sequence is a sink. Root any spanning
tree and check each child before its parent. Each nonroot
vertex then has a later neighbor, so only the root is a sink.
This construction minimizes $L$ in $O(n+|E|)$ time.

On the three-vertex path $u$--$v$--$w$, there are two
sinks if $v$ comes first and one otherwise. Swapping
adjacent checks $u$ and $v$ thus raises $L$ in $(u,v,w)$
but leaves it unchanged in $(w,u,v)$. Fixed pairwise
ordering costs would give the same change in both cases,
since no other pair changes order. In any connected
noncomplete graph, the first three vertices on a shortest
path between nonadjacent vertices induce such a path.
With all other checks fixed before these three, the
earlier sinks stay fixed and the path contributes exactly
as above.
\end{proof}

The first-order loss guides sequence selection in the
weak-noise limit. At finite noise, two faults in the
same pass can flip the same sign. A check between the
flips can detect the first error. If both flips precede
the check, they cancel on that sign. Sequences with the
same first-order loss can therefore yield different
output fidelities. To compare these sequences,
we follow the distribution of errors among the targets
that pass each successive check.

\subsection{Postselection and correlations}
\label{sec:postselection}
A check that detects one error removes the entire
target from the ensemble, along with any other errors
it carries. Postselection can therefore change the
error probability even at a vertex left untouched by
the check.

Consider an isotropic target with fidelity $F_0=0.8$
on the path $1$--$2$--$3$. With perfect auxiliary
states, gates and readout, check 1 acts only on
qubits 1 and 2 and leaves all three signs unchanged.
The table gives the joint probabilities for the
outcome of check 1 and the sign at 3.
\begin{center}
\begin{tabular}{@{}l@{\hspace{1.2em}}c@{\hspace{1.2em}}c@{}}
\toprule
Check 1 & Correct sign at 3 & Wrong sign at 3 \\
\midrule
Pass & $29/35$ & $2/35$ \\
Fail & $2/35$ & $2/35$ \\
\bottomrule
\end{tabular}
\end{center}
The input error probability at 3 is $4/35$, the sum
of the entries in the right column. After check 1 passes, only the
top row remains. Normalizing this row gives an error
probability of $2/31$ at 3. Check 3 is therefore less
likely to fail if it follows check 1 than if it comes
first.

The same calculation applies to an ideal check at
any vertex $v$. Let $q_i=\Pr(s_i=1)$ be the error
probability at each vertex just before the check, and
let $M_{iv}=\Pr(s_i=s_v=1)$ for $i\ne v$. In the
table, $M_{13}$ is the bottom right entry. Since the
check passes exactly when $s_v=0$, a fraction
$q_i-M_{iv}$ of all targets pass with sign $i$ wrong.
Dividing by the acceptance probability $1-q_v$ gives
the error probability among the accepted targets,
\begin{equation}
 q'_i=\frac{q_i-M_{iv}}{1-q_v}
     =q_i-\frac{\operatorname{Cov}(s_i,s_v)}{1-q_v}.
 \label{eq:pair-state}
\end{equation}
Postselection lowers the error probability at $i$
when the signs are positively correlated and raises
it when they are negatively correlated. For uncorrelated
signs the probability stays unchanged.

A single fault can create such correlations during
the pass. In Fig.~\ref{fig:propagation}, the auxiliary
$X_{a_5}$ error flips signs 3, 4 and 6 together.
A later ideal check at 4 rejects targets with this
error pattern even if checks 3 and 6 have already
passed.

\section{Reduced dynamics with PairMoment}
\label{sec:pair}
\label{sec:algorithms}

The joint distribution of two signs tells us how
an ideal check at one vertex changes the error
probability at the other. We show that the same
information determines the probability of passing
two successive noisy checks at these vertices. This
observation motivates PairMoment, a reduced model
for tracking the target and estimating its fidelity
along a sequence. We then examine why a search can
discard an optimal sequence even when the current
fidelity is known exactly.

\subsection{The PairMoment state}
\label{sec:pair-state-update}

We define the \emph{PairMoment state} $(\bm q,M)$ of
a graph-diagonal target by the first and second
moments of its binary graph-basis label $\bm s$,
\begin{equation}
 \begin{aligned}
 q_i    &=\mathbb E[s_i]=\Pr(s_i=1),\\
 M_{ij} &=\mathbb E[s_i s_j]=\Pr(s_i=1,s_j=1).
 \end{aligned}
 \label{eq:pairmoment-state}
\end{equation}
The vector $\bm q$ and the symmetric matrix $M$
describe the ensemble conditioned on all preceding
checks having passed. Since $M_{ii}=q_i$, we track
$n(n+1)/2$ probabilities. We initialize them from
the input target and update $(\bm q,M)$ to
$(\bm q',M')$ after each accepted check.

For any two vertices $v$ and $i$, three entries of
$(\bm q,M)$ determine the joint distribution of
their stabilizer signs,
\begin{equation}
 \begin{array}{c|cc}
  &s_i=0&s_i=1\\ \hline
  s_v=0&1-q_v-q_i+M_{iv}&q_i-M_{iv}\\
  s_v=1&q_v-M_{iv}&M_{iv}
 \end{array}.
 \label{eq:binary-pair-table}
\end{equation}
Setting $v=1$ and $i=3$ recovers the table for the
three-vertex path in Sec.~\ref{sec:postselection}.
The signs at the endpoints are correlated even
though the vertices share no edge. We therefore
track all pairs of vertices.

For an ideal check at $v$, the two rows correspond
to passing and failing the check. Normalizing the
top row gives $q'_i$ in Eq.~\eqref{eq:pair-state}.
Before normalization, its left entry gives the
fraction of incoming targets that pass both this
check and a subsequent ideal check at $i$,
\[
 \Pr(\text{both pass})=(1-q_v)(1-q'_i)
                       =1-q_v-q_i+M_{iv}.
\]
At fixed $q_v$ and $q_i$, a larger $M_{iv}$ means
greater overlap between the sets of targets that
would fail the two checks. Fewer distinct targets
are then rejected. The two ideal checks commute,
but the sequence preceding them can change this
overlap. If these are the last two checks, the
final fidelity is the incoming fidelity divided
by their joint acceptance probability, since both
checks preserve every ideal target and correct
no errors.

For a noisy check at $v$, fix the auxiliary label
and the hardware faults. These determine which row
passes and whether sign $i$ flips. The row sum gives
the probability of passing. The right entry gives
the probability of passing with sign $i$ wrong if
the sign is unchanged, and the left entry does so
if it flips. For example, if the check accepts
$s_v=1$ and flips sign $i$, a fraction $q_v$ of
the incoming targets pass and a fraction $q_v-M_{iv}$
pass with sign $i$ wrong.

A single gate fault can affect both the outcome
of the test and the sign flip. We average the
selected entry over the joint distribution of the
auxiliary label and hardware faults, then divide
by the row sum averaged over the same distribution.
This gives $q'_i$ for every $i$, including $i=v$,
where the off-diagonal entries vanish.

The next check at $i$ uses a fresh auxiliary state
and independent hardware noise. Its probability of
passing depends on the accepted targets only through
$q'_i$. Thus the exact PairMoment state $(\bm q,M)$
before the first check determines the probability
of passing both checks.
Since even the ideal result depends on $M_{iv}$ at
fixed $\bm q$, second order is the lowest order that
suffices for a general input.

\subsection{PairMoment updates and fidelity estimation}
\label{sec:pair-closure}

Suppose the target passes check $v$ and the next two
checks are at $i$ and $j$. Predicting their joint
acceptance probability generally requires the updated
pair moment $M'_{ij}$. Consider first an ideal check at $v$.
Of the targets with both $s_i=1$ and $s_j=1$, it
rejects those with $s_v=1$. Conditioning on
acceptance gives
\[
 M'_{ij}=\frac{M_{ij}-T}{1-q_v},
 \qquad T=\Pr(s_i=s_j=s_v=1).
\]
The updated pair thus depends on the third moment
$T$. For a noisy check, the auxiliary label and
hardware faults specify which value of $s_v$ passes
and which incoming values of $s_i$ and $s_j$ leave
both signs wrong. We again need the joint distribution
of three signs when $v$ lies outside the pair. For
pairs containing $v$, the two-sign table suffices.

To know $T$ when we reach $v$, we could track it
from the start of the sequence. But to update $T$
after an earlier ideal check at a fourth vertex,
we would need the probability that all four signs
are wrong. More generally, when we check a vertex
outside a set of $k$ vertices, updating their joint
error probability can require a moment of order
$k+1$. Tracking all moments
through order $n$ would leave us with one moment
for every subset of vertices. Including normalization,
we would again have to store $2^n$ coefficients,
just as many as in the full graph-basis distribution.

In PairMoment we truncate the moment hierarchy at second
order. This choice retains the correlations needed
to predict the joint acceptance of two successive
checks while keeping the storage cost quadratic
in $n$. We use the noisy check map without expanding
in the error rates, so even a first moment $q_i$ can
include contributions from several faults.

\begin{figure*}[t]
 \centering
 \includegraphics[width=.98\textwidth]{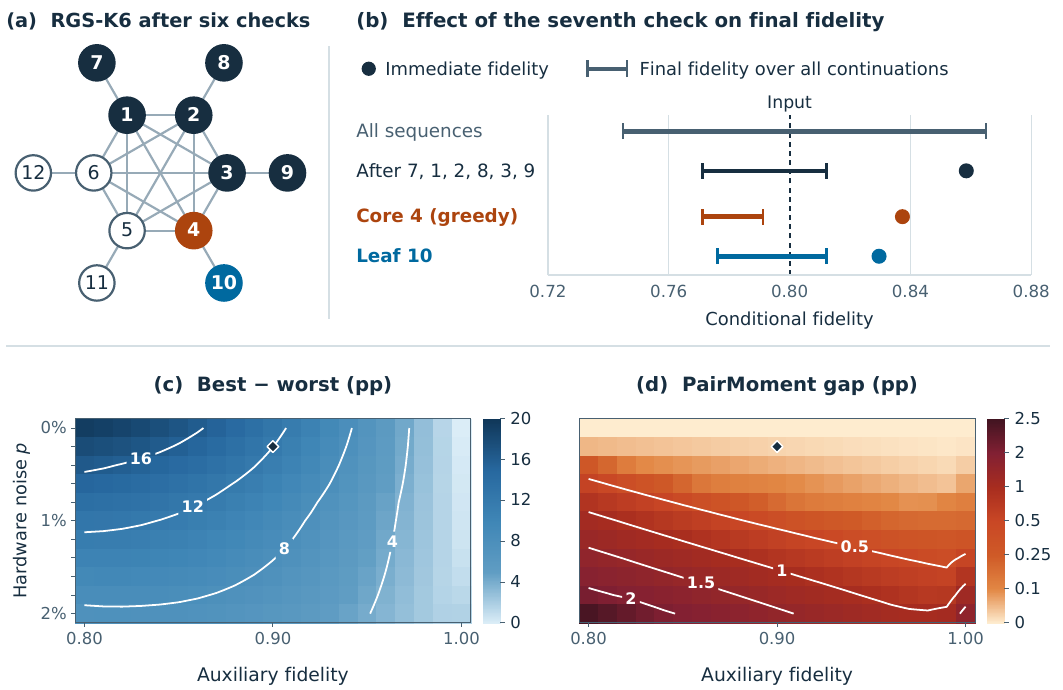}
 \caption{A greedy choice at the seventh step can rule out every
 purifying continuation on RGS-$K_6$. We use isotropic preparations
 with $F_0=0.8$.
 \textbf{(a)} The dark vertices mark the first six greedy checks
 $(7,1,2,8,3,9)$. By symmetry, core~4 and leaf~10 represent the
 two distinct choices for the seventh check.
 \textbf{(b)} Dots give the fidelity immediately after the indicated
 checks. The left and right endpoints of each segment give the
 lowest and highest final fidelities over all continuations.
 The first row includes all sequences. The second fixes the first
 six checks as in (a). The parties could stop after these checks
 at a fidelity of $0.859$, higher than any continuation of this
 prefix can achieve but below the global optimum of $0.865$ in
 the first row. To isolate the effect of order, we compare
 sequences that check each vertex once.
 The last two rows compare the choices for the seventh check.
 Greedy selects core~4 over leaf~10 for its higher immediate
 fidelity (the dot farther to the right).
 Yet even the best of the $5!=120$ continuations after core~4 reaches only
 $0.791$, below the input fidelity (dashed line). Checking leaf~10
 instead allows a final fidelity of $0.812$.
 \textbf{(c)} The fidelity difference
 $F_{\max}-F_{\min}$ between the best and worst sequences reaches
 $19.4$ percentage points (pp).
 \textbf{(d)} The gap $F_{\max}-\Fcond(\hat\pi)$ between the optimum
 and the fidelity of the sequence $\hat\pi$ selected using PairMoment
 stays below $2.5$~pp across the grid.
 Both heatmaps compare complete sequences with no fixed prefix.
 Colors and white contours give differences in pp. Each color
 scale is linear between ticks.
 Diamonds mark the setting of (a,b), $\Faux=0.90$ and
 $p=p_2=p_m=0.2\%$.}
 \label{fig:branch}
\end{figure*}

The approximation enters when we update a pair
that excludes $v$. For three binary signs, the
three incoming pair tables determine all eight
joint probabilities once we specify $T$. We estimate
$T$ by maximizing the entropy of this distribution
while preserving the pair tables~\cite{jaynes1957}.
We use this estimate to update $M_{ij}$ and pass
only the updated PairMoment state $(\bm q',M')$
to the next check (Appendix~\ref{app:local-pair-recursion}).
In Sec.~\ref{sec:hierarchy}
we test whether retaining third moments improves
our estimates of the pair probabilities and leads
to sequences with higher output fidelity.

The fidelity is the probability that \emph{all}
signs are correct. Even an exact PairMoment state
can leave this probability undetermined. For example,
the uniform distributions on even and odd parity
of three bits have the same $(\bm q,M)$, but their
all-zero probabilities are $1/4$ and zero. We therefore
need a score for ranking candidate states.

A pair table gives the probability that one sign
is correct given that another is correct. Conditioning
on two other signs would again require a triple.
We therefore arrange the signs on a tree. For each
sign except the root, we condition only on its parent
being correct. Multiplying these conditional probabilities
by the probability that the root is correct gives
our estimate of the fidelity.

We favor pairs for which knowing one sign reduces
the uncertainty about the other. The average
reduction is their mutual information, which we
compute from Eq.~\eqref{eq:binary-pair-table}. We
choose the spanning tree $\mathcal T$ with the
largest total mutual information along its
edges~\cite{chowliu1968}. Evaluating the resulting tree
distribution at the all-zero label gives the fidelity
score (Appendix~\ref{app:scorer-conventions})
\begin{equation}
 \widehat F_{\mathcal T}=
 \prod_i (1-q_i)\prod_{(i,j)\in\mathcal T}
            \frac{1-q_i-q_j+M_{ij}}{(1-q_i)(1-q_j)} .
 \label{eq:tree-fidelity}
\end{equation}
The first product gives the fidelity for independent
signs. If two signs on a tree edge tend to be wrong
on the same targets, they are also more likely to
be correct together than independence would predict.
Their contribution to the second product is then
greater than one. The tree follows correlations in
the target and can differ from the physical graph.
We choose a new tree for each score and retain
all pairs for subsequent checks.

With the required auxiliary and hardware marginals
tabulated in advance and the precision of the
entropy maximization fixed, the update and the
score each take $O(n^2)$ operations per check.

\subsection{Limits of merging prefixes by fidelity}
\label{sec:information-cost}

PairMoment reduces the cost of evaluating each
sequence. There are still $n!$ possible sequences.
A search that explores only a fraction
of them must decide which partial sequences, or
\emph{prefixes}, to retain and how to extend them.
We use exact states in the next two examples to
separate these decisions from errors in the model.

\begin{figure*}[t]
 \centering
 \includegraphics[width=.98\textwidth]{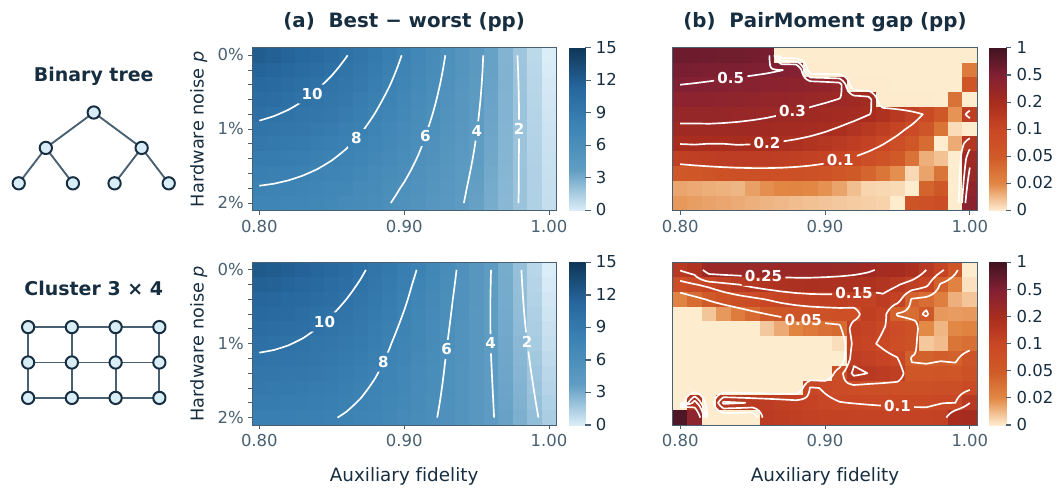}
 \caption{On both the binary tree and the open $3\times4$ cluster,
 reordering the checks can change the output fidelity by more than
 $12$ percentage points (pp), yet PairMoment consistently finds
 near-optimal sequences. We use isotropic preparations with $F_0=0.8$
 and vary $\Faux$ and $p=p_2=p_m$ on the same grid as in
 Fig.~\panelref{fig:orders}{a}.
 \textbf{(a)} The fidelity difference $F_{\max}-F_{\min}$ between
 the best and worst sequences is largest at the lowest auxiliary
 fidelity with perfect gates and readout. The white contours extend
 farther to the right on the cluster, where the difference is
 generally larger at the same $\Faux$ and $p$.
 \textbf{(b)} Stronger sequence dependence need not lead to a larger
 gap between PairMoment and the global optimum. On the cluster,
 PairMoment finds globally optimal sequences over a broad region
 of low auxiliary fidelity and intermediate hardware noise where
 the best and worst sequences still differ substantially in fidelity.
 On both graphs, the gap $F_{\max}-\Fcond(\hat\pi)$ for the sequence
 $\hat\pi$ selected using PairMoment stays below one percentage point
 throughout the grid. Colors and white contours show fidelity
 differences in pp. Each column shares a color scale, linear
 between ticks.}
 \label{fig:quality}
\end{figure*}

Two prefixes that check the same vertices in
different orders admit the same continuations.
A natural dynamic programming rule would keep
only the prefix with the highest current fidelity
for each set of checked vertices.

Consider the optimal sequence \textsf{A} on Primary7
at the diamond in Fig.~\panelref{fig:orders}{d}
($F_0=0.8$, $\Faux=0.85$, $p=0.1\%$).
Exchanging checks 3 and 5 in its prefix $(7,6,3,5)$
raises the fidelity from $0.8427$ to $0.8430$.
The rule therefore favors $(7,6,5,3)$. Appending
$(4,1,2)$ to both prefixes reverses their ranking.
The same exchange lowers the final fidelity from
the optimum of $0.8213$ to $0.8196$. The rule thus
discards \textsf{A} and, by the reflection
$3\leftrightarrow4$, the only other optimal sequence.

\subsection{Limits of one-step greedy selection}
\label{sec:greedy-selection}
We now fix a single prefix and consider how to
extend it. One-step greedy selection chooses the
unused check that gives the highest immediate
conditional fidelity. This is the single-step
criterion of Ref.~\cite{stloukalova2026} applied
to a complete pass.

The six cores of RGS-$K_6$ form a clique, and each
core $i$ has one leaf $i+6$ [Fig.~\panelref{fig:branch}{a}].
A leaf check consumes a Bell pair, whereas a core check
consumes a seven-qubit star. We use isotropic
preparations with $F_0=0.8$, $\Faux=0.90$ and
$p_2=p_m=0.2\%$. With ties broken by vertex index,
the first six greedy checks $(7,1,2,8,3,9)$ leave
three equivalent core--leaf pairs unchecked. The global
optimum is already out of reach, but a purifying
continuation still exists.

At the seventh step, checking core~4 gives a higher
immediate fidelity than checking leaf~10 ($0.837$ versus
$0.830$). This greedy choice rules out every purifying
continuation [Fig.~\panelref{fig:branch}{b}].
To see how the order affects error detection, consider
the Bell pair used to check leaf~10. An error on this
pair can flip sign~4. If the parties have already checked
core~4, no check of that sign remains. If they check
leaf~10 first, the subsequent check of core~4 can still
detect the flip.

On Primary7, changing the order within a prefix
changes the error distribution presented to the
same remaining checks. On the repeater, the choice
of the next check also changes which signs remain
untested. In both cases, the current fidelity alone
cannot tell us which errors the remaining checks
can detect.

\begin{figure*}[t]
 \centering
 \includegraphics[width=.99\textwidth]{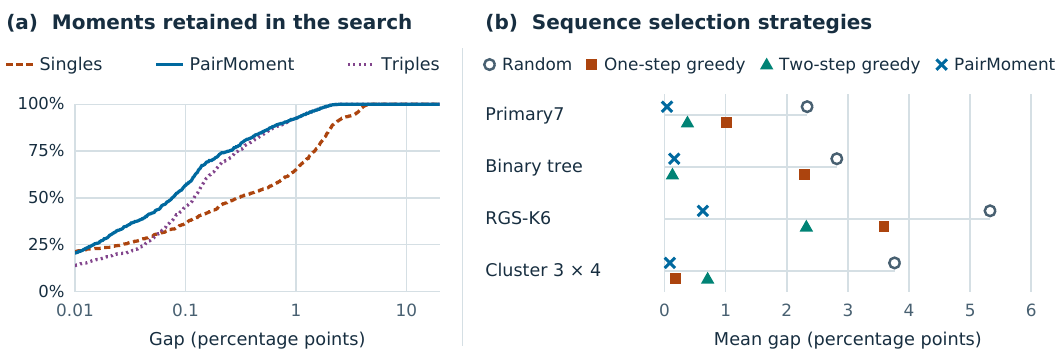}
 \caption{PairMoment finds near-optimal sequences using only first
 and second moments. We evaluate conditional output fidelities
 using the full graph-basis distribution and measure the gap to
 the global optimum found by exhaustive search
 [Eq.~\eqref{eq:shortlist-gaps}].
 \textbf{(a)} We use the same search procedure with three models
 that retain moments up to first order (Singles), second order
 (PairMoment) or third order (Triples). We pool the graph and noise
 settings common to all three models (Appendix~\ref{app:q-summary}).
 Each curve gives the fraction of settings with a gap at or below
 the value on the horizontal axis. At $0.1$ percentage points,
 only the PairMoment curve lies above $50\%$. The median gap falls
 by a factor of nearly four from Singles to PairMoment and
 increases again with Triples.
 \textbf{(b)} For each graph, symbols farther to the left indicate
 smaller mean gaps over the full grid. Vertical offsets separate
 nearby symbols. All strategies use the same auxiliary states
 and circuits for a complete pass. Random selection draws uniformly
 from all $n!$ sequences on each attempt, so sequences with higher
 acceptance probabilities contribute more often to accepted outputs.
 Both greedy strategies track all $2^n$ graph-basis coefficients
 to look ahead one or two checks. PairMoment tracks $O(n^2)$
 moments per candidate, yet gives the smallest mean gap on
 Primary7, RGS-$K_6$ and the open cluster. On the binary tree,
 PairMoment and two-step greedy selection both come close to the
 global optimum.}
 \label{fig:comparison}
\end{figure*}

To isolate the effect of errors already present,
suppose that all remaining checks are ideal. Let
$F$ be the current fidelity and $U$ the probability
that one or more signs are wrong but all untested
signs are correct. The remaining checks accept a
fraction $F+U$ of the targets, giving a final
fidelity of $F/(F+U)$. In both examples the
choice with higher $F$ also leaves a larger ratio
$U/F$ (Appendix~\ref{app:continuation}). Even an
ideal continuation would therefore favor the
original prefix of \textsf{A} on Primary7 and
leaf~10 on the repeater.

These examples motivate retaining several prefixes,
even when they cover the same set of vertices.
With PairMoment we can evaluate each possible
extension using the conditional state $(\bm q,M)$
of its own prefix.

\section{Sequence selection across graph topologies}
\label{sec:results}
\label{sec:benchmark}

To assess how well PairMoment guides the choice among
competing prefixes, we evaluate the conditional output
fidelity of the selected sequence independently of the
score used in the search. On small graphs, we can
compare different moment representations and selection
strategies against the global optimum obtained by
exhaustive enumeration.
On larger graphs, we test whether the selected sequence
raises the target fidelity above its initial value.

\subsection{Near-optimal sequences across topologies}
\label{sec:topologies}
\label{sec:exact-benchmark}

Using PairMoment, we find a near-optimal sequence
for every combination of graph, auxiliary fidelity
and hardware noise on our grid.

The PairMoment update is independent of how we
score the conditional state $(\bm q,M)$ and how we
search over sequences. We use the tree score and choose
beam search as a convenient way to retain competing
prefixes whose ranking can change with later checks.
To limit the cost of tracking these alternatives, we
fix the width at $B=32$ across graph sizes and state
representations. We extend each retained prefix by every
unused check and keep up to $B$ extensions with the
highest scores. With two checks left, we score both
completions of each prefix and select the highest-scoring
sequence. Thus at each setting PairMoment scores only
$2B=64$ complete sequences out of $7!=5{,}040$ or
$12!=479{,}001{,}600$ possible permutations.

\begin{table*}[t]
 \caption{PairMoment gives the highest mean output fidelity on each
 graph when we average over settings where all four strategies raise
 the fidelity above $F_0=0.8$. Compared with uniform random
 selection, PairMoment has a lower probability of passing all checks
 in one attempt, yet uses fewer auxiliary qubits per accepted
 output. Each attempt stops at the first failed check. The lower
 auxiliary qubit cost of failed attempts with PairMoment more than
 offsets the cost of the extra attempts. We use isotropic
 preparations and vary $\Faux$ from $0.80$ to $1.00$ in steps of
 $0.01$ and $p=p_2=p_m$ from $0\%$ to $2\%$ in steps of $0.2$
 percentage points. The retained settings have equal weight (124 for
 Primary7, 129 for the binary tree, 63 for RGS-$K_6$ and 62 for the
 open cluster). The 1-step and 2-step columns denote greedy
 selection. Bold entries mark the highest fidelity, highest
 acceptance probability and lowest auxiliary qubit cost in each
 row.}
 \label{tab:resources}
 \centering
 \setlength{\tabcolsep}{1pt}
 \renewcommand{\arraystretch}{1.12}
 \begin{tabular*}{\textwidth}{@{\extracolsep{\fill}}lcccc!{\hspace{0.65em}}cccc!{\hspace{0.65em}}cccc@{}}
 \toprule
 & \multicolumn{4}{c}{\footnotesize Conditional output fidelity (\%)}
 & \multicolumn{4}{c}{\footnotesize Acceptance probability (\%)}
 & \multicolumn{4}{c}{\footnotesize Auxiliary qubits per accepted output} \\
 \cmidrule(lr){2-5}\cmidrule(lr){6-9}\cmidrule(l){10-13}
 \footnotesize Graph
       & \footnotesize Random & \footnotesize 1-step & \footnotesize 2-step & \footnotesize\textbf{PairMoment}
       & \footnotesize Random & \footnotesize 1-step & \footnotesize 2-step & \footnotesize\textbf{PairMoment}
       & \footnotesize Random & \footnotesize 1-step & \footnotesize 2-step & \footnotesize\textbf{PairMoment} \\
 \midrule
 Primary7 & 88.56 & 89.35 & 89.79 & \textbf{90.02} & \textbf{44.53} & 44.15 & 43.96 & 43.84 & 34.284 & 33.848 & 33.774 & \textbf{33.574} \\
 Binary tree & 88.69 & 89.10 & 90.44 & \textbf{90.52} & \textbf{45.12} & 44.93 & 44.34 & 44.27 & 30.691 & \textbf{30.332} & 30.472 & 30.335 \\
 RGS-$K_6$ & 87.92 & 88.48 & 89.77 & \textbf{90.13} & \textbf{33.86} & 33.74 & 33.18 & 33.05 & 108.064 & 103.733 & 105.721 & \textbf{102.832} \\
 $3\times4$ cluster & 87.70 & 89.12 & 88.96 & \textbf{89.15} & \textbf{36.54} & 35.98 & 36.04 & 35.97 & 85.544 & 85.011 & 85.063 & \textbf{84.990} \\
 \bottomrule
 \end{tabular*}
\end{table*}

We chose Primary7 for its combination of a cycle,
reflection symmetry and inequivalent leaves.
The depth-two binary tree illustrates loss-tolerant
encoding in one-way quantum repeaters~\cite{borregaard2020}.
For all-photonic quantum repeaters, we consider the
repeater graph state RGS-$K_6$ with its fully connected
core~\cite{azuma2015,buterakos2017}.
The open $3\times4$ cluster is a patch of the square
lattice used in measurement-based quantum
computation~\cite{raussendorf2003}.

We use isotropic preparations with $F_0=0.8$ and
the same grid as in Fig.~\panelref{fig:orders}{a}.
The auxiliary fidelity runs from $0.80$ to $1.00$ in
steps of $0.01$, and the common gate and readout error
rate $p$ runs from $0\%$ to $2\%$ in steps of $0.2$
percentage points. We give each setting equal weight
in grid averages.

For each sequence $\hat\pi$ selected by a search,
we compute its output fidelity from the full
graph-basis distribution. Exhaustive enumeration
gives the best and worst output fidelities
(Appendix~\ref{app:controller-details}). We measure
the gap to the global optimum by
\begin{equation}
 D(\hat\pi)=F_{\max}-\Fcond(\hat\pi).
 \label{eq:shortlist-gaps}
\end{equation}

On each graph, the difference $F_{\max}-F_{\min}$
between the best and worst sequences is largest
at the lowest auxiliary fidelity with perfect
gates and readout [Figs.~\panelref{fig:orders}{a},
\panelref{fig:branch}{c} and \panelref{fig:quality}{a}].
On the repeater, reordering the same twelve checks
changes the output fidelity by as much as $19.4$
percentage points. PairMoment finds a globally
optimal sequence at this point and at every other
auxiliary fidelity on the $p=0\%$ row of
Fig.~\panelref{fig:branch}{d}.

Across the full parameter grid, the output fidelity
of the sequence selected with PairMoment stays
within $2.5$ percentage points of the global optimum
on the repeater. On Primary7, the binary tree and
the open cluster, the gap is less than one
percentage point at every setting
[Figs.~\panelref{fig:orders}{c} and \panelref{fig:quality}{b}].
On average, $F_{\max}-F_{\min}$ is larger on the cluster
than on the binary tree, yet PairMoment comes closer
to the optimum on the cluster.

When $F_{\max}$ is only slightly above $F_0$, even a small
gap can prevent purification. On the cluster, PairMoment
finds a purifying sequence at every grid point where
one exists, even with noisy gates and readout.
With ideal hardware, the same holds for all graphs in
Fig.~\ref{fig:share}. At the first nonzero point on
the cluster curve, for example, fewer than $1\%$ of
all sequences raise the fidelity.

As $\Faux$ increases, the fraction of purifying sequences
rises more gradually on the repeater than on the cluster.
An error transferred by a leaf check on the repeater
flips only the sign of its core. It escapes detection
if the core has already been checked, and few sequences
place every leaf before its core. On the cluster,
both endpoints of each edge have other neighbors.
A fault at either endpoint can therefore remain
detectable elsewhere even after the other endpoint
has been checked.

\subsection{PairMoment versus first- and third-order models}
\label{sec:hierarchy}

PairMoment retains the information needed to predict
how passing one check changes the probability of
passing the next. To test how much this information
matters for selecting a complete sequence, we keep
the search procedure fixed and vary which moments
we retain for each candidate
[Fig.~\panelref{fig:comparison}{a}].

Suppose check $v$ cannot flip sign $i$, where $i\ne v$.
The Singles model treats the signs as independent
and leaves $q_i$ unchanged when the check passes.
If the two signs tend to be wrong together, however,
the targets rejected at $v$ are more likely to carry
an error at $i$. PairMoment uses $M_{iv}$ to update
$q_i$ among the targets that pass. Two prefixes with
identical first moments can therefore give different
probabilities of passing check $i$ once check $v$
has passed.

When updating a pair requires a third moment $T$,
PairMoment estimates it by maximum entropy. The
third-order model tracks $T$ for every triple and
uses maximum entropy for the required fourth moments
(Appendix~\ref{app:third-dynamics}). Along the same
sequences, tracking triples reduces the root-mean-square
error in $M_{ij}$ to about one quarter of its value
with PairMoment. Yet PairMoment gives the smaller
median gap to the optimum.

The search keeps or discards a prefix according to
its rank. A common shift in the estimated fidelities
of two prefixes leaves their ranking unchanged.
Much smaller errors in opposite directions can reverse
the ranking of two nearly tied prefixes and eliminate
the better continuation. With channel probabilities
tabulated in advance and the precision fixed,
PairMoment captures the effect of postselection on
individual error probabilities with $O(n^2)$ storage
per candidate and $O(n^2)$ work per check. Tracking
triples raises both costs to $O(n^3)$.

\subsection{Comparison of sequence selection strategies}
\label{sec:strategy}

We now compare our PairMoment search with the one-step
and two-step greedy strategies adapted from the
lookahead criteria of Stloukalova
et al.~\cite{stloukalova2026} and with uniform random
selection [Fig.~\panelref{fig:comparison}{b}]. Random
selection gives the parties a baseline when they have
no information about which sequences perform well.

On every graph, one-step greedy selection gives higher
mean output fidelity than random selection. Extending
the lookahead to two checks helps most on the binary
tree but lowers the mean fidelity on the open cluster.
The graph determines which signs a single fault can
flip together and which later checks can reveal it.
Even with the exact state, greedy selection can miss
the benefit of postselection several checks later.

Our search follows several competing prefixes using
just $n(n+1)/2$ moments for each. A prefix with lower
current fidelity can yield a higher final fidelity
if the remaining checks can detect a larger fraction
of its errors. As we extend each prefix, we update
its pair moments and reassess which sequence is more
promising. Over the full grid on the repeater, our
search raises the mean output fidelity by $4.70$
percentage points over random selection and by $1.69$
points over two-step greedy selection.

These gains require no additional quantum operations
in a complete pass. To compare the cost of obtaining a
purified output, we now restrict attention to settings
where all four strategies raise the fidelity above
$F_0$ (Table~\ref{tab:resources}). Our PairMoment search
ranks candidates by estimated fidelity alone. Yet on
every graph, it also uses fewer auxiliary qubits per
accepted output on average than random selection.

The savings are largest on the repeater. PairMoment
typically places the six leaf checks first. If any of
these checks fails, the parties have used only Bell
pairs and save all six seven-qubit stars required for
the core checks.

On the repeater, the mean probability that a single
attempt produces an accepted, error-free output is
nearly the same for PairMoment and random selection.
The lower acceptance probability with PairMoment
comes almost entirely from accepting fewer erroneous
targets.
This increases the fidelity of the accepted ensemble
(Appendix~\ref{app:acceptance}).

The relation between acceptance probability and output
fidelity can be made exact when comparing a sequence
with its reverse. For the
noise model of Sec.~\ref{sec:noisy-transitions}, suppose that
reversing the sequence leaves the noise of each check
unchanged. If the target is isotropic with
$2^{-n}<F_0<1$, the direction with lower acceptance
probability gives higher conditional fidelity
(Appendix~\ref{app:reversal-test}).

\subsection{Finding purifying sequences on large graphs}
\label{sec:large-clusters}

On a large graph of bounded degree, the parties can use
small auxiliary states even when preparing a second copy
of the target is impractical. For a 36-qubit target,
however, storing the $2^{36}$ coefficients of even one
graph-basis distribution requires 512~GiB in double precision.
With PairMoment we track only 666 probabilities per
candidate and can use the same search as for the
smaller graphs. Since we cannot exhaustively compare
all $36!$ sequences to find the global optimum, we use
the input fidelity $F_0$ as the benchmark
for both PairMoment and random selection.

We consider an open $6\times6$ cluster, two $6\times3$
clusters joined by one edge, and ten graphs obtained by
rewiring the open cluster while preserving the degree
of each vertex. Preparation errors can accumulate over
all 36 target qubits, whereas each auxiliary state has
at most five qubits. We therefore lower the initial
target fidelity from $0.8$ to $F_0=0.6$ and take
$\Faux=0.96$. This target fidelity is slightly below
that achieved for a 30-qubit two-dimensional cluster
state on a superconducting processor~\cite{cao2023cluster}.
Our choice of $p_2=p_m=1\%$ is conservative compared
with recent trapped-ion benchmarks, where both the
two-qubit gate infidelity and the combined single-qubit
preparation and measurement error are below
$0.1\%$~\cite{ransford2026helios}.

\begin{table}[tb]
 \caption{PairMoment finds a purifying sequence on every
 36-qubit graph tested. On each graph, even the best of
 128 uniformly sampled sequences lowers the fidelity
 below $F_0=0.6$. With the same 36 checks, PairMoment
 achieves a conditional output fidelity about five
 percentage points above the median for the random
 sequences. We use isotropic preparations with
 $\Faux=0.96$ and $p_2=p_m=1\%$. For the ten
 degree-preserving rewirings of the open cluster, we
 report the median and maximum over all $1{,}280$ random
 sequences and the mean fidelity of the ten sequences
 selected by PairMoment. On each graph we estimate all
 fidelities using the same sample of auxiliary and
 hardware errors, drawn independently of the search
 (Appendix~\ref{app:large-evaluation}).}
 \label{tab:large-sequences}
 \centering
 \setlength{\tabcolsep}{3pt}
 \renewcommand{\arraystretch}{1.08}
 \begin{tabular*}{\columnwidth}{@{\extracolsep{\fill}}lccc@{}}
 \toprule
 & \multicolumn{2}{c}{Random sequences} & \\
 \cmidrule(lr){2-3}
 Graph & Median & Best sampled & \textbf{PairMoment} \\
 \midrule
 $6\times6$ cluster & 0.5633 & 0.5781 & \textbf{0.6167} \\
 Bridged cluster & 0.5648 & 0.5799 & \textbf{0.6175} \\
 Rewired graphs (10) & 0.5634 & 0.5863 & \textbf{0.6159} \\
 \bottomrule
 \end{tabular*}
\end{table}

The rewired graphs in Table~\ref{tab:large-sequences}
let us vary the connectivity while keeping the size of
each auxiliary state fixed. Consider a vertex of degree
four. Its check always uses a five-qubit star, and an
$X$ error transferred to that vertex flips the stabilizer
signs of its four neighbors. Rewiring changes which
vertices are neighbors and hence which checks can
reveal the error if performed later.

PairMoment uses the new neighborhoods to update the
moments. With the same search we find purifying
sequences for both cluster geometries and a distinct
one for each of the ten rewirings. The parties can thus
plan \mbox{partial distillation} on large graphs without
deriving a separate ordering rule for each topology.

\section{Discussion}
\label{sec:discussion}
\label{sec:design}

The order of the stabilizer checks gives us an additional
degree of freedom in designing \mbox{partial distillation}
protocols. Circuit design controls how faults propagate
to the target~\cite{krastanov2019,wang2026ghz,wang2026}.
The order of the checks determines which of the resulting
errors can still be detected. Even with the circuits and
auxiliary states fixed, changing the sequence can turn a
loss of fidelity into a gain without adding a single
quantum operation to the pass.

Even at the same fidelity, two target states can have
different error distributions. The same remaining checks
can therefore detect different fractions of their errors.
In PairMoment we track the error probability of each
stabilizer sign and the pair moments that describe how
postselection at one site changes the error probabilities
at others.
This reduced model requires only quadratic storage per
candidate and can guide a search even when the full
graph-basis distribution is too large to store. The
same state update can be used with different scoring
rules and search algorithms.

The sequence also determines which auxiliary states
the parties consume on failed attempts. Detecting an
error before consuming a large auxiliary state can save
enough qubits to offset the cost of more frequent retries.
Our search ranked candidate sequences by their estimated
fidelity, with no penalty for auxiliary qubit consumption.
Yet relative to uniform random selection, it both raised
the mean output fidelity and reduced the mean number of
auxiliary qubits consumed per accepted output.

On large graphs, we used the same PairMoment search to
find purifying sequences across different topologies.
We fixed one check per vertex to isolate the effect of
order. A natural extension is to choose which checks
to perform and how often. The parties could repeat a
check if later operations are likely to have disturbed
the sign it tested, or skip a check if the errors it
introduces outweigh those it can reveal. PairMoment
could guide these decisions by estimating how each
choice changes the state seen by subsequent checks.
A network could then choose both which auxiliary states
to prepare and when to use them, according to the
entanglement available in each neighborhood.

\section*{Data and Code Availability}
The data and code for reproducing the numerical results
are available on GitHub at
\url{https://github.com/Mingyuan1231/GraphStatePartialDistillation}.

\section*{Acknowledgements}
I am grateful to Stefan Krastanov for his encouragement
and support of this work.
The U.S. National Science Foundation funded this research
through grants 1941583, 2346089, 2402861, 2522101, and 2615830.

\section*{AI Use Disclosure}
I used OpenAI Codex (GPT-6) to assist with code development,
numerical implementation, figure preparation, and manuscript
revision. I take full responsibility for the scientific
content of this paper.

\renewcommand{\bibpreamble}{\raggedright\interlinepenalty=10000\relax}
\bibliography{references}

\onecolumngrid
\appendix

\section{Exact and reduced descriptions of a stabilizer check}
\label{app:channels}

The same fault can flip the measured parity and several target
signs. We derive the joint distribution of these flips and use
it to update either the full graph-basis distribution or the
moments retained by PairMoment.

\subsection{CNOT propagation and the accepted channel}
\label{app:physical-channel}

Let $L_v=X_{a_v}\prod_{u\in N_G(v)}Z_{a_u}$ and
$L_u=X_{a_u}Z_{a_v}$ be the center and leaf generators of the
auxiliary star. Conjugating the generators by the CNOT layer
in Eq.~\eqref{eq:check-circuit} gives
\begin{equation}
 U_v^\dagger L_v U_v=L_v K_v,\qquad
 U_v^\dagger K_u U_v=K_u L_u\quad(u\in N_G(v)).
 \label{eq:generator-conjugation}
\end{equation}
All other generators are unchanged, including $K_v$ and each $L_u$.
For input labels $(\bm s,\bm b)$, the measured eigenvalue of $L_v$
is therefore $(-1)^{b_v+s_v}$, and the new eigenvalue of each
neighboring $K_u$ is $(-1)^{s_u+b_u}$. These give the acceptance
condition and target shift in Eqs.~\eqref{eq:ideal-acceptance}
and~\eqref{eq:ideal-check-map}.

\paragraph{Correlated errors in the parity and the target.}
At site $k\in N_G[v]$, let $P_k$ and $Q_k$ denote the Pauli
operators acting on the target and auxiliary qubits, respectively,
after the CNOT. For isotropic gate noise,
\begin{equation}
 \Pr(P_k,Q_k)=
 \begin{cases}
  1-p_2,&(P_k,Q_k)=(I,I),\\
  p_2/15,&\text{otherwise}.
 \end{cases}
 \label{eq:gate-pauli-model}
\end{equation}
The CNOTs act on disjoint qubit pairs, so these post-gate faults can
all be placed after the ideal layer. Let $e_k$ indicate a readout
error, with $\Pr(e_k=1)=p_m$. The measured auxiliary Pauli $O_k$
is $X$ at the center and $Z$ on each leaf. Write $\nu(P,O)=1$
if $P$ and $O$ anticommute and zero otherwise. For the local factor
$K_i|_k$ of generator $K_i$, the changes in the target signs and in
the recorded parity are
\begin{equation}
 \begin{aligned}
 \eta_i&=\bigoplus_{k\in N_G[v]}\nu(P_k,K_i|_k),\\
 \mu&=\bigoplus_{k\in N_G[v]}
                  \bigl(\nu(Q_k,O_k)\xor e_k\bigr).
 \end{aligned}
 \label{eq:hardware-record}
\end{equation}
Write $H_v(\bm\eta,\mu)$ for their joint distribution.
For a pair $i,j$ we tabulate the contributions to $(\eta_i,\eta_j,\mu)$
from the 16 Pauli pairs and both values of $e_k$ at each
site. Adding these contributions modulo two across independent
sites gives the required marginal of $H_v$ while preserving the
correlations induced by a single gate fault.

\paragraph{The accepted check.}
For a fixed auxiliary label and hardware faults, check $v$
accepts exactly one value $c_v$ of $s_v$ and changes the target label
to $\bm s'=\bm s\xor\bm\delta_v$, where
\begin{equation}
 c_v=b_v\xor\mu,\qquad
 \bm\delta_v=\tau_v(\bm b)\xor\bm\eta .
 \label{eq:noisy-check-rule}
\end{equation}
The auxiliary label $\bm b$ has distribution $p_v^{\rm aux}$ and is
independent of the hardware faults. For each $\bm b$, fixing
$(\bm\delta_v,c_v)$ fixes $(\bm\eta,\mu)$, so
\begin{equation}
 \mathcal K_v(\bm\delta,c)
 =\Pr(\bm\delta_v=\bm\delta,c_v=c)
 =\sum_{\bm b}p_v^{\rm aux}(\bm b)
       H_v\bigl(\bm\delta\xor\tau_v(\bm b),c\xor b_v\bigr).
 \label{eq:check-record}
\end{equation}
An input label $\bm s$ passes and becomes $\bm x$ precisely when
$c_v=s_v$ and $\bm\delta_v=\bm x\xor\bm s$. Thus the linear map
on unnormalized populations has entries
\begin{equation}
 A_v(\bm x,\bm s)=\mathcal K_v(\bm x\xor\bm s,s_v).
 \label{eq:accepted-operator}
\end{equation}
Write $\bm p$ for the vector of graph-basis probabilities $p(\bm s)$
and $w_x=\Pr(c_v=x)$ for the probability of passing given $s_v=x$.
With $\bm1$ the all-ones vector, the acceptance probability and
conditional state are
\begin{equation}
 \alpha_v=\bm1^\top A_v\bm p=w_0(1-q_v)+w_1q_v,\qquad
 \bm p'=\frac{A_v\bm p}{\alpha_v}\quad(\alpha_v>0).
 \label{eq:conditional-check}
\end{equation}
Independence of the auxiliary state and hardware gives
$w_0-w_1=\mathbb E[(-1)^{b_v}]\mathbb E[(-1)^\mu]$.

\subsection{Exact propagation in the graph basis}
\label{app:exact}
To evaluate Eq.~\eqref{eq:sequence-objective}, we can postpone
normalization until the end of the pass. For $\pi=(v_1,\ldots,v_n)$
write $A_\pi=A_{v_n}\cdots A_{v_1}$, with the same convention for
any subsequence.
Each entry of $\bm z_\pi=A_\pi\bm p_0$
is the probability per attempt of passing every check and ending
with the corresponding label. Hence
\begin{equation}
 \Pacc(\pi)=\bm1^\top\bm z_\pi,\qquad
 \Fcond(\pi)=\frac{z_\pi(\bm0)}{\Pacc(\pi)}\quad(\Pacc(\pi)>0).
 \label{eq:pass-propagation}
\end{equation}

\paragraph{Stabilizer moments.}
We evaluate this product without forming the matrices $A_v$.
For the unnormalized weights $z(\bm s)$ after a prefix, we track
one coefficient for each subset $Q\subseteq V$,
\[
 \chi_Q(\bm s)=(-1)^{\sum_{i\in Q}s_i},\qquad
 x_Q=\sum_{\bm s}z(\bm s)\chi_Q(\bm s).
\]
Here $\chi_Q(\bm s)$ is the eigenvalue of $\prod_{i\in Q}K_i$.
The empty-set coefficient $x_\varnothing$ is the probability of
passing the prefix. For $x_\varnothing>0$ the conditional
expectation of the stabilizer product is $r_Q=x_Q/x_\varnothing$.
At first and second order these expectations encode exactly the
PairMoment state,
\[
 r_{\{i\}}=1-2q_i,\qquad
 r_{\{i,j\}}=1-2q_i-2q_j+4M_{ij}\quad(i\ne j).
\]

For a fixed record $(\bm\delta_v,c_v)$, the outgoing eigenvalue
is $\chi_Q(\bm s)\chi_Q(\bm\delta_v)$ and the indicator of
acceptance is $[1+(-1)^{s_v+c_v}]/2$. Averaging their product over
the record in Eq.~\eqref{eq:check-record} introduces two factors,
\begin{equation}
 \xi_v(Q)=\mathbb E[\chi_Q(\bm\delta_v)],\qquad
 \zeta_v(Q)=\mathbb E[(-1)^{c_v}\chi_Q(\bm\delta_v)].
 \label{eq:record-moment-weights}
\end{equation}
The record is independent of the incoming label. Since
$(-1)^{s_v}\chi_Q(\bm s)=\chi_{Q\triangle\{v\}}(\bm s)$, summing
over the incoming weights gives
\[
 x'_Q=\tfrac12\bigl[\xi_v(Q)x_Q+
                   \zeta_v(Q)x_{Q\triangle\{v\}}\bigr].
\]
The symmetric difference $Q\triangle\{v\}$ removes $v$ from $Q$
if present and adds it otherwise. Setting $Q=\varnothing$ gives
the new total weight $x'_\varnothing=\alpha_v x_\varnothing$,
where $\alpha_v$ is the conditional probability of passing
check $v$. In particular, $\zeta_v(\varnothing)=w_0-w_1$.
For $\alpha_v>0$ we obtain
\begin{equation}
 r'_Q=\frac{\xi_v(Q)r_Q+\zeta_v(Q)r_{Q\triangle\{v\}}}{2\alpha_v},
 \qquad 2\alpha_v=1+\zeta_v(\varnothing)r_{\{v\}} .
 \label{eq:conditional-stabilizer-moments}
\end{equation}
The term $r_{Q\triangle\{v\}}$ couples a moment of order $|Q|$
to the next higher order only when $v\notin Q$.

\paragraph{Isotropic auxiliary states.}
For an isotropic auxiliary state, the parity of any nonempty
subset of auxiliary bits has the same bias
$\kappa_v=\Faux-(1-\Faux)/(2^{m_v}-1)$.
With uniform hardware rates, $\zeta_v(Q)$ is independent of $Q$.
Denote it by $\zeta_v$.
Let $\gamma_2=1-16p_2/15$ and let $h_v(Q)$ count the
sites in $N_G[v]$ on which the stabilizer product $\prod_{i\in Q}K_i$
has a nonidentity Pauli factor. Then
\[
 \begin{aligned}
 \xi_v(Q)&=
 \begin{cases}
 \gamma_2^{h_v(Q)},&Q\cap N_G(v)=\varnothing,\\
 \kappa_v\gamma_2^{h_v(Q)},&Q\cap N_G(v)\ne\varnothing,
 \end{cases}\\
 \zeta_v&=\kappa_v\gamma_2^{m_v}(1-2p_m)^{m_v}.
 \end{aligned}
\]
In $\xi_v(Q)$ the sign depends on the auxiliary label only if
$Q$ contains a leaf of the star. In $\zeta_v(Q)$ the parity always
includes the center bit, so averaging over the auxiliary label
gives a factor of $\kappa_v$ even for
$Q=\varnothing$. At each gate the auxiliary Pauli in this parity
is nonidentity. The joint Pauli product therefore has the same
depolarizing factor $\gamma_2$ regardless of the target factor.

Averaging $x_Q$ over all subsets cancels every nonzero label,
leaving $z(\bm0)$. The conditional fidelity is therefore
$2^{-n}\sum_{Q\subseteq V}x_Q/x_\varnothing$ for
$x_\varnothing>0$. With the channel weights prepared, the reference
stores $2^n$ entries and uses $O(2^n)$ work per check, providing exact
fidelities for comparison with the reduced models.

\subsection{Updating the PairMoment state}
\label{app:local-pair-recursion}

For each pair $i,j$, nonnegativity of the distribution in
Eq.~\eqref{eq:binary-pair-table} requires $0\le q_i,q_j\le1$ and
\begin{equation}
 \max(0,q_i+q_j-1)\le M_{ij}\le\min(q_i,q_j).
 \label{eq:pair-feasibility}
\end{equation}
The initial moments are marginals of the supplied target. For an
isotropic $n$-qubit target with $n\ge2$, they are
\begin{equation}
 q_i=\frac{2^{n-1}(1-\Fzero)}{2^n-1},
 \qquad M_{ij}=\frac{2^{n-2}(1-\Fzero)}{2^n-1}\quad(i\ne j).
 \label{eq:pair-initialization}
\end{equation}

\paragraph{Single and pair updates.}
Write $p_{iv}(x,z)=\Pr(s_i=x,s_v=z)$ for the incoming pair table
and $p_{ijv}(x,y,z)=\Pr(s_i=x,s_j=y,s_v=z)$ for the corresponding
three-sign distribution. Repeated indices refer to the same bit.
From the check record $\mathcal K_v$ in Eq.~\eqref{eq:check-record},
we need only the shifts at $i$ or at $i,j$ together with the
accepted bit $c_v$. Denote these marginals by $\mathcal K_{v;i}$
and $\mathcal K_{v;ij}$, respectively, with $c_v$ as the last argument.

To obtain these marginals we combine the hardware flips with the
auxiliary center bit and at most two leaf bits.
Fixing $k$ distinct bits of $\bm b$ to $\bm y$ leaves
$2^{m_v-k}$ possible auxiliary labels. Only $\bm y=\bm0$ admits the
ideal label. For an isotropic auxiliary state this gives
\begin{equation}
 \Pr(\bm b_S=\bm y)=\frac{1-\kappa_v}{2^k}
       +\kappa_v[\bm y=\bm0],
 \qquad S\subseteq N_G[v],\quad |S|=k.
 \label{eq:exact-aux-marginal}
\end{equation}
Square brackets around a condition denote its indicator.
This formula gives both auxiliary marginals without enumerating
all labels of the auxiliary state.

For $s_v=z$ the check passes if $c_v=z$. An incoming bit $s_i=x$
then leaves the check with $s'_i=1$ if $(\bm\delta_v)_i=1\xor x$.
Applying the same rule to $j$ gives, for $\alpha_v>0$,
\begin{align}
 q'_i&=\frac{1}{\alpha_v}\sum_{x,z}p_{iv}(x,z)
       \mathcal K_{v;i}(1\xor x,z),
 \label{eq:single-contraction}\\
 M'_{ij}&=\frac{1}{\alpha_v}\sum_{x,y,z}p_{ijv}(x,y,z)
       \mathcal K_{v;ij}(1\xor x,1\xor y,z).
 \label{eq:pair-contraction}
\end{align}
Both updates use the same incoming PairMoment state $(\bm q,M)$.

Suppose $i\ne v$ and check $v$ cannot flip sign $i$.
Only postselection can then change $q_i$. Weighting the rows of
Eq.~\eqref{eq:binary-pair-table} by $w_0$ and $w_1$ gives
\begin{equation}
 q'_i=\frac{w_0(q_i-M_{iv})+w_1 M_{iv}}{\alpha_v}
     =q_i-\frac{w_0-w_1}{\alpha_v}\operatorname{Cov}(s_i,s_v).
 \label{eq:noisy-postselection}
\end{equation}
For an ideal check, $w_0=1$ and $w_1=0$, recovering
Eq.~\eqref{eq:pair-state}. If both rows are equally likely to pass,
postselection leaves $q_i$ unchanged even for correlated signs.

\paragraph{Maximum-entropy completion.}
For distinct $i,j,v$, the input to Eq.~\eqref{eq:pair-contraction}
requires the eight cells $p_{xyz}=p_{ijv}(x,y,z)$. With $T=p_{111}$, the
pair tables give
\begin{equation}
 \begin{aligned}
 p_{000}&=1-q_i-q_j-q_v+M_{ij}+M_{iv}+M_{jv}-T, &
 p_{111}&=T,\\
 p_{001}&=q_v-M_{iv}-M_{jv}+T, &
 p_{110}&=M_{ij}-T,\\
 p_{010}&=q_j-M_{ij}-M_{jv}+T, &
 p_{101}&=M_{iv}-T,\\
 p_{100}&=q_i-M_{ij}-M_{iv}+T, &
 p_{011}&=M_{jv}-T .
 \end{aligned}
 \label{eq:closure-cells}
\end{equation}
Intersecting the eight constraints $p_{xyz}\ge0$ gives the
allowed interval for $T$. A single point fixes the distribution.
An empty interval means that no joint distribution reproduces
the supplied pairs, even if each pair satisfies
Eq.~\eqref{eq:pair-feasibility} separately.

On a nondegenerate interval the entropy
$\mathcal H(T)=-\sum_{x,y,z}p_{xyz}\log p_{xyz}$ has derivatives
\begin{equation}
 \mathcal H'(T)=\log
 \frac{p_{000}p_{011}p_{101}p_{110}}
      {p_{001}p_{010}p_{100}p_{111}},\qquad
 \mathcal H''(T)=-\sum_{x,y,z}\frac{1}{p_{xyz}}<0
 \label{eq:closure-derivative}
\end{equation}
in the interior. The first derivative decreases from $+\infty$
to $-\infty$, so bisection gives the unique maximizer $T^*$.
\paragraph{Effect on later checks.}
For the same three signs, the expectation of $K_iK_jK_v$ is
\[
 r_{\{i,j,v\}}=1-2(q_i+q_j+q_v)+4(M_{ij}+M_{iv}+M_{jv})-8T .
\]
With exact incoming singles and pairs, replacing $T$ by $T^*$
therefore changes $r_{\{i,j,v\}}$ by $-8(T^*-T)$ and leaves the
outgoing singles exact. If we check $v$ and then $j$,
Eq.~\eqref{eq:conditional-stabilizer-moments} gives
\begin{equation}
 \widehat M'_{ij}-M'_{ij}
 =-\frac{\zeta_v(\{i,j\})}{\alpha_v}(T^*-T),\qquad
 \widehat q''_i-q''_i
 =-\frac{\zeta_j(\{i\})}{\alpha'_j}
     \bigl(\widehat M'_{ij}-M'_{ij}\bigr).
 \label{eq:closure-to-single}
\end{equation}
Here hats denote PairMoment estimates and $\alpha'_j$ is the
probability of passing check $j$ after check $v$ passes.
Since $q_v$ and $q'_j$
are exact, PairMoment predicts both acceptance probabilities
exactly. The error in $q''_i$ can change the predicted
acceptance of a third check at $i$.
\subsection{Estimating fidelity from a tree of pair probabilities}
\label{app:scorer-conventions}

Write $p_i$ and $p_{ij}$ for the single and pair distributions
specified by $(\bm q,M)$. For each edge of a candidate tree use
the mutual information
\[
 I_{ij}=\sum_{x,y}p_{ij}(x,y)\log\frac{p_{ij}(x,y)}{p_i(x)p_j(y)},
\]
omitting zero-probability cells. On a tree $\mathcal T$, edge
tables that agree on their shared vertices define the distribution
\begin{equation}
 \widehat p_{\mathcal T}(\bm s)=
 \prod_i p_i(s_i)\prod_{(i,j)\in\mathcal T}
                 \frac{p_{ij}(s_i,s_j)}{p_i(s_i)p_j(s_j)} .
 \label{eq:tree-distribution}
\end{equation}
We fix deterministic signs to their unique values and evaluate
the product on the remaining support. Summing out leaves in
succession recovers all selected marginals and proves normalization.
Evaluating the product at $\bm s=\bm0$ gives
Eq.~\eqref{eq:tree-fidelity}.

For any distribution $u$ with these same node and edge marginals,
taking the expectation of $\log\widehat p_{\mathcal T}$ gives
\begin{equation}
 D_{\mathrm{KL}}(u\|\widehat p_{\mathcal T})
 =\mathcal H(\widehat p_{\mathcal T})-\mathcal H(u)
 =\sum_i\mathcal H(p_i)-\sum_{(i,j)\in\mathcal T}I_{ij}-\mathcal H(u).
 \label{eq:tree-entropy}
\end{equation}
The tree distribution thus maximizes entropy for the selected
marginals~\cite{wainwright2008}. When all pairs are exact, taking
$u$ to be the true distribution shows why maximizing the sum of
edge weights minimizes the divergence~\cite{chowliu1968}.
The score is exact if the state factorizes on the selected tree.
For other states the same edge marginals can correspond to
different probabilities of the all-zero label.

We start the tree at vertex 1 and successively add the edge of
highest mutual information connecting the tree to an unvisited
vertex. In a tie we choose the new vertex with the lowest index
and retain its first parent. We compute mutual information from
the original probabilities and apply a floor of $10^{-15}$ only
when taking logarithms in the fidelity score.

\subsection{Third-order updates and computational cost}
\label{app:third-dynamics}

The third-order model in Fig.~\panelref{fig:comparison}{a} stores
$r_Q$ for $|Q|\leq3$. With exact incoming moments,
Eq.~\eqref{eq:conditional-stabilizer-moments} gives exact updates
for all singles, all pairs and every triple containing the
checked vertex $v$. For a triple $Q$
excluding $v$, the same equation requires one more coefficient,
$r_S$ with $S=Q\cup\{v\}$. The joint distribution is
\begin{equation}
 p_S(\bm s_S)=2^{-4}
 \left[\sum_{R\subsetneq S}r_R\chi_R(\bm s)
              +r_S\chi_S(\bm s)\right].
 \label{eq:four-sign-completion}
\end{equation}
Nonnegativity of these 16 probabilities restricts $r_S$ to
an interval. As for a triple, we maximize entropy on this
interval whenever it is nonempty. The score still uses only
singles and pairs, so the additional moments affect selection
through the state updates.

\paragraph{Cost of state updates and search.}
A PairMoment state contains $n$ single probabilities and
$\binom n2$ pair probabilities. With the auxiliary and hardware marginals tabulated,
the sums in Eqs.~\eqref{eq:single-contraction} and
\eqref{eq:pair-contraction} have constant size. At fixed precision
the scalar entropy optimization takes a bounded number of steps
per pair. Updating the state and constructing a maximum-weight
tree on the dense graph of pairs each take $O(n^2)$ work.
Retaining $\binom n3$ triples raises the storage and update work
per candidate to $O(n^3)$, since each triple requires at most
one four-sign completion.

For the search in Sec.~\ref{sec:exact-benchmark}, extending at most
$B$ prefixes by each remaining check gives $O(Bn^2)$ updates in
total, including both completions when two checks remain.
PairMoment therefore takes $O(Bn^4)$ work for this search.
Retaining the highest-scoring extensions as they are generated
requires $O(Bn^2)$ storage for the evolving states.

All sequences share the channel tables. For isotropic auxiliary states
Eq.~\eqref{eq:exact-aux-marginal} gives the auxiliary marginals directly.
Combining at most $n$ gate contributions for each of $O(n^3)$ choices
of a center and a pair takes at most $O(n^4)$ work once per setting.

\section{From fault records to ordering costs}
\label{app:combinatorial-details}

When each vertex is checked once, a fixed record of faults and
a sequence determine a unique input label that passes all checks.
Restricting this construction to a single fault gives the
first-order loss and shows how it depends on the order of the checks.

\subsection{Accepted inputs and the first-order loss}
\label{app:weak-noise-coefficients}

Each check uses a fresh auxiliary state and independent hardware operations.
We can therefore draw its shift and accepted bit from
Eq.~\eqref{eq:check-record} before choosing the check sequence.
Denote a complete record by
$\omega=\{(\bm\delta_v,c_v):v\in V\}$, with weight
$W(\omega)=\prod_v\mathcal K_v(\bm\delta_v,c_v)$. Neither this
weight nor the total shift $\bigoplus_v\bm\delta_v$ depends on
the sequence.

Each check requires $s_v=c_v$ immediately before its shift.
Undoing all earlier flips fixes the unique input $\bm s_{\rm in}^\pi$
that passes. Applying the current and later flips to $c_v$
gives the corresponding output $\bm s_{\rm out}^\pi$. Thus
\begin{equation}
 \begin{aligned}
  (\bm s_{\rm in}^\pi)_v&=c_v\xor\bigoplus_{u\prec_\pi v}(\bm\delta_u)_v,\\
  (\bm s_{\rm out}^\pi)_v&=c_v\xor(\bm\delta_v)_v\xor
                 \bigoplus_{v\prec_\pi u}(\bm\delta_u)_v .
 \end{aligned}
 \label{eq:compatible-label}
\end{equation}
Summing over records gives the probabilities per attempt of
acceptance and of an accepted ideal output, respectively,
\begin{align}
 \Pacc(\pi)&=\sum_\omega W(\omega)p_0(\bm s_{\rm in}^\pi(\omega)),
 \label{eq:record-acceptance}\\
 J(\pi)&=\sum_{\omega:\,\bm s_{\rm out}^\pi(\omega)=\bm0}
             W(\omega)p_0(\bm s_{\rm in}^\pi(\omega)).
 \label{eq:record-success}
\end{align}

These expressions hold for any number of faults. Their difference
$\Pacc(\pi)-J(\pi)$ is the probability per attempt of accepting
an erroneous output. It vanishes in a fault-free pass because
only the ideal input passes all checks.

To obtain the first-order loss, fix the input distribution with
$F_0=p_0(\bm0)>0$ and scale the auxiliary preparation and hardware
error rates in proportion to $\epsilon$. Only records with one
fault contribute to the linear term in $\Pacc(\pi)-J(\pi)$.
Since $\Pacc(\pi)=F_0+O(\epsilon)$, dividing this term by $F_0$
gives the linear term in $1-\Fcond(\pi)$.

Let $S_v$ and $R_v$ denote the sets of vertices checked before
and after $v$, respectively. Write
$\lambda_{v,\mathcal D,c}\epsilon+O(\epsilon^2)$ for the total
probability of a single fault at $v$ with accepted bit $c_v=c$
and flip set $\mathcal D=\operatorname{supp}(\bm\delta_v)$.
All other checks are ideal. For this event the unique accepted
input $\bm s^*$ in Eq.~\eqref{eq:compatible-label} satisfies
\begin{equation}
 \operatorname{supp}(\bm s^*)=(\mathcal D\cap R_v)\cup
                  \begin{cases}\{v\},&c=1,\\\varnothing,&c=0.\end{cases}
 \label{eq:event-input-label}
\end{equation}
Earlier checks require zeros on $S_v$. On $R_v$, the input errors
must exactly cancel the flips in $\mathcal D\cap R_v$.
The output is ideal precisely when $\operatorname{supp}(\bm s^*)=\mathcal D$. Summing the
remaining contributions gives
\begin{align}
 1-\Fcond(\pi)&=\epsilon L(\pi)+O(\epsilon^2),
 \qquad L(\pi)=\sum_v\ell_v(S_v),\label{eq:predecessor}\\
 \ell_v(S_v)&=\sum_{\substack{\mathcal D,c:\\\mathcal D\ne\operatorname{supp}(\bm s^*)}}
 \lambda_{v,\mathcal D,c}\frac{p_0(\bm s^*)}{F_0}.
 \label{eq:local-event-cost}
\end{align}

For an ideal input, a nonempty $\mathcal D$ with $c=0$ contributes the
product
\begin{equation}
 \lambda_{v,\mathcal D,0}\prod_{u\in\mathcal D\setminus\{v\}}[u\prec_\pi v].
 \label{eq:predecessor-interactions}
\end{equation}
Moving any one of these checks past $v$ is enough to detect the
fault. The same expression gives the leading contribution when
$1-F_0=O(\epsilon)$, since a single fault and a preexisting error
then occur together only at second order. For a fixed imperfect
input the weight in Eq.~\eqref{eq:local-event-cost} also accounts
for errors that the fault corrects.

Only the relative positions of $v$ and the vertices in
$\mathcal D\setminus\{v\}$ matter for this event. An error in the auxiliary state
can flip only neighboring signs, so $\mathcal D\subseteq N_G(v)$. A gate fault at $j\in N_G[v]$ has
$\mathcal D\subseteq N_G[j]$, which contains $v$. Thus one fault can
couple up to $\max_j d_j$ ordering decisions, even though the
union over all faults at $v$ may reach every vertex at distance
two. A readout fault has $\mathcal D=\varnothing$ and gives an
order-independent first-order contribution.

\subsection{Cancellation over a complete pass}
\label{app:isotropic-ordering}

A fault at a neighboring gate can make the cost of a single
check depend on a vertex two edges away. For isotropic sources
and identical gate error rates, these contributions simplify
when we sum over the checks in which the same physical qubit
participates.

\begin{proposition}[Order dependence of the leading loss]
\label{prop:neighbor-loss}
Assume the independent faults of Sec.~\ref{sec:noisy-transitions},
an isotropic target with $2^{-n}\le F_0\le1$ and isotropic
auxiliary states. Set $\Faux=1-a\epsilon$, $p_2=g\epsilon$ and
$p_m=m\epsilon$ with common nonnegative rates. Write
$w=b/F_0$ with $b$ as in Eq.~\eqref{eq:target-isotropic}.
As in Sec.~\ref{sec:local-preparation}, let $k_v=|N_G(v)\cap S_v|$ count
the neighbors checked before $v$ and let $t(\pi)$ count the
nonisolated sinks, i.e., vertices with $k_v=d_v>0$. Define
\begin{equation}
 S(\pi)=\sum_v\frac{a(2^{k_v}-1)}{2^{d_v+1}-1}
               +\frac{2g}{15}t(\pi).
 \label{eq:isotropic-cost}
\end{equation}
Let $\bar\pi=(v_n,\ldots,v_1)$ denote the reverse of
$\pi=(v_1,\ldots,v_n)$. For a constant $C$ independent of the order,
\begin{equation}
 L(\pi)=C+(1-w)S(\pi)-wS(\bar\pi).
 \label{eq:forward-reverse-loss}
\end{equation}
If $a>0$, every minimizer of $L$ checks each leaf before its
neighbor whenever that neighbor has degree at least two.
\end{proposition}

\begin{proof}
We use Eq.~\eqref{eq:local-event-cost} to prove the formula. The
compatible input has relative weight one for the ideal label
and $w$ for every other label.

\emph{Errors in the auxiliary state.}
Of the $2^{d_v+1}-1$ nonzero auxiliary labels at check $v$, exactly
$2^{d_v-k_v}-1$ give a perfect output on their compatible input.
They have a correct center and flip a nonempty subset of the
later neighbors. Among the remaining labels, $2^{k_v}-1$ have
an ideal compatible input. These flip only earlier neighbors
and have a correct center. Giving all erroneous outputs weight
$w$ and adding $1-w$ for those from an ideal input yields
\begin{equation}
 \begin{aligned}
 \ell_v^{\rm aux}(S_v)=\frac{a}{2^{d_v+1}-1}
 \bigl[&(1-w)(2^{k_v}-1)\\
 &+w(2^{d_v+1}-2^{d_v-k_v})\bigr].
 \end{aligned}
 \label{eq:compact-aux}
\end{equation}
Reversing replaces $k_v$ by $d_v-k_v$. Thus this expression
equals $aw$ plus the contribution of auxiliary-state preparation at $v$ to
$(1-w)S(\pi)-wS(\bar\pi)$. Readout errors contribute
$(d_v+1)mw$, independently of the order.

\emph{Gate faults.}
A gate fault acting trivially on the target changes at most the
accepted bit and has order-independent cost.
Fix a target qubit $j$ and a nonidentity target Pauli at its gate
in check $v\in N_G[j]$. Each value of the accepted bit $c$ occurs
at rate $2g/15$, since two of the four auxiliary Paulis give
each parity. For a nonempty flip set $\mathcal D$, summing over $c$ in
Eq.~\eqref{eq:local-event-cost} gives
\begin{equation}
 \frac{2g}{15}\left(
  2w+(1-w)[\mathcal D\cap R_v=\varnothing]-w[\mathcal D\cap S_v=\varnothing]
 \right).
 \label{eq:gate-order-indicators}
\end{equation}
Indeed, both compatible inputs have relative weight $w$ except
that the input for $c=0$ has weight one if no flipped sign is
checked later. One input is corrected exactly if no flipped
sign was checked earlier. Its support is $\mathcal D$, so it carries weight $w$.

It suffices to sum the first indicator over $v\in N_G[j]$.
Reversing the order gives the other sum. For $Z_j$, $\mathcal D=\{j\}$,
so the count is $1+d_j-k_j$. Summing over $j$ gives $n+|E|$ in
either direction. For $Y_j$, $\mathcal D=N_G[j]$, and only the last check
in this set contributes. For $X_j$ at a nonisolated vertex,
$\mathcal D=N_G(j)$. The last neighbor always contributes, and $j$ itself
contributes precisely when it follows every neighbor. For an
isolated vertex the $X_j$ shift vanishes. Hence the only
order-dependent count is the number of nonisolated sinks,
giving the gate term in Eq.~\eqref{eq:isotropic-cost}.
The cancellation uses the same gate error rate at every
occurrence of qubit $j$.

\emph{Ordering a leaf and its neighbor.}
Suppose a leaf $u$ follows its neighbor $v$ of degree $d\ge2$.
Move $u$ to just before $v$ to obtain $\pi'$. Only the edge
$\{u,v\}$ changes orientation. In $S(\pi)$ the move saves $a/3$
at $u$ and increases the preparation term at $v$ by
\[
 \frac{a\,2^{k_v}}{2^{d+1}-1}
 \le \frac{a\,2^{d-1}}{2^{d+1}-1}<\frac a3
 \qquad (a>0).
\]
The leaf ceases to be a sink and only $v$ can become one, so
$S(\pi')<S(\pi)$. In the reversed sequences, the same edge change
runs in the opposite direction, giving $S(\overline{\pi'})>S(\bar\pi)$.
Since $0\le w\le1$, Eq.~\eqref{eq:forward-reverse-loss} gives
$L(\pi')<L(\pi)$.
\end{proof}

\paragraph{Single-fault count for Proposition~\ref{prop:physical}.}
In the local preparation model, a single Pauli error on
the target flips at least one sign because every vertex
has a neighbor. This gives the input loss in
Eq.~\eqref{eq:physical-loss}. Such an error precedes all
checks and is detected during an otherwise ideal pass.
A readout flip alone also causes rejection. Since acceptance
tends to one, only faults that pass and leave an error
contribute to the leading output loss.

On an auxiliary star, only a center $X$ or a leaf $Z$
preserves the parity while changing a leaf sign. The
center error survives at each sink. For each edge, a
leaf $Z$ escapes in just one direction, when the later
check disturbs the earlier sign. These two contributions
give $x\,t(\pi)+z|E|$.

The target is ideal at zeroth order, so we can set
$w=0$ in the gate count above. For each nonidentity
target Pauli, two of the 15 equally likely gate faults
preserve the measured parity.
On a connected graph with $n\geq2$, the counts above give
$n+|E|$ locations for $Z$, $n$ for $Y$ and $n+t(\pi)$ for
$X$. Multiplying their sum by $2g/15$ gives the gate
term in Eq.~\eqref{eq:physical-loss}.

\section{Evaluating and comparing selected sequences}
\label{app:selection-protocol}

We first calculate the probability that errors present after a
prefix escape the remaining ideal checks. On small graphs we
compare the final fidelity of each selected sequence with the
exhaustive optimum and separately test the predicted states along
the sequence. On larger graphs we evaluate the selected sequences
on common samples of circuit faults.

\subsection{Errors invisible to the remaining checks}
\label{app:continuation}

For the two examples in Secs.~\ref{sec:information-cost}
and~\ref{sec:greedy-selection}, let $S$ be the set of checked
vertices and $p(\bm s)$ the conditional graph-basis distribution after
a prefix. The ideal weight and the error weight confined to $S$ are
\begin{equation}
 F=p(\bm0),\qquad
 U=\sum_{\varnothing\ne\operatorname{supp}(\bm s)\subseteq S}
       p(\bm s).
 \label{eq:hidden-errors}
\end{equation}
On Primary7 the rule in Sec.~\ref{sec:information-cost} retains
$(7,6,3)$ and $(7,6,5)$ for their respective sets. Appending
5 to the first and 3 to the second brings both to
$S=\{3,5,6,7\}$. Of the $4!$ orders of $S$, $(7,6,5,3)$ has
the highest current fidelity. Summing the probabilities of the
15 nonzero labels supported on $S$ and dividing by $F$ gives
$U/F\simeq0.0731$ for this prefix and $0.0730$ for $(7,6,3,5)$.

On RGS-$K_6$, we start from the state after $(7,1,2,8,3,9)$
and apply the noisy map for each choice of the seventh check in
Fig.~\panelref{fig:branch}{a}. The ratio $U/F$ is about $0.097$
after core~4 and $0.089$ after leaf~10.

\subsection{Finding the optimum on small graphs}
\label{app:controller-details}

Primary7 has edges $12,23,24,35,45,56,67$, with $ij$ joining
$i$ and $j$. We number the complete binary tree of depth two
from its root, with parent $\lfloor i/2\rfloor$ for vertex $i>1$.
For RGS-$K_6$ we use the labeling in Fig.~\panelref{fig:branch}{a}.
We number the open $3\times4$ cluster by rows and connect
nearest neighbors.

We evaluate every sequence directly on both seven-vertex graphs.
On the repeater, relabeling the six core--leaf pairs leaves the
input, the noise and the fidelity invariant. On the cluster we
use row and column reflections. Consecutive checks can also
be exchanged when neither can flip the sign tested by the other.
For each fault record the two input constraints then stay the
same and the shifts add in either order. A gate at a site in
$N_G[v]$ can affect signs up to distance two from $v$, while
auxiliary errors reach only its neighbors. Thus checks at
distance greater than two commute, as do nonadjacent checks
with perfect gates.

These reductions preserve the extrema. To find the fraction of
purifying sequences in Fig.~\ref{fig:share}, we weight each
representative by the number of labeled permutations it represents,
giving every sequence equal weight regardless of acceptance.

The cluster calculation uses the linearity of the accepted maps.
Split $\pi$ into two halves $\pi_L$ and $\pi_R$, so that
$A_\pi=A_{\pi_R}A_{\pi_L}$. Let $\bm e_{\bm0}$ denote the unit
vector at the ideal label. The probabilities of acceptance and
of an accepted ideal output are
\begin{equation}
 \Pacc(\pi)=(A_{\pi_R}^\top\bm1)^\top A_{\pi_L}\bm p_0,\qquad
 J(\pi)=(A_{\pi_R}^\top\bm e_{\bm0})^\top A_{\pi_L}\bm p_0 .
 \label{eq:split-evaluation}
\end{equation}
For each choice of six vertices in the first half, we propagate the
input through the corresponding prefixes and the two final tests
backward through the complementary suffixes.
This reuses each half across many complete sequences
while retaining all $2^{12}$ coefficients. The conditional fidelity
is $\Fcond(\pi)=J(\pi)/\Pacc(\pi)$.

We test $\Fcond>F_0$ before rounding. The setting marked by
diamonds in Fig.~\ref{fig:orders} lies between grid rows and
does not enter the grid averages. When several sequences attain
the maximum within $10^{-12}$, Fig.~\panelref{fig:orders}{d}
shows one of them.

\subsection{Separating state estimation from sequence selection}
\label{app:q-summary}

In Fig.~\panelref{fig:comparison}{a}, the Singles model replaces
$p_{iv}(x,z)$ by $p_i(x)p_v(z)$ for $i\ne v$ in
Eq.~\eqref{eq:single-contraction} and scores by $\prod_i(1-q_i)$.
PairMoment and the third-order model use the same tree score.
We break score ties lexicographically for all three models.

\paragraph{Common paths and settings.}
Equation~\eqref{eq:shortlist-gaps} measures the quality of the
selected sequence. To compare state estimates on identical paths,
we propagate both PairMoment and the third-order model along
every distinct sequence in the union of their final candidate lists.
At each depth we compute the root-mean-square error in $M_{ij}$
relative to exact propagation over all paths and all $i<j$.
We average this error over depths and then over settings.

We use all settings in Fig.~\panelref{fig:comparison}{b}.
The three-model comparison in Fig.~\panelref{fig:comparison}{a}
uses the 851 settings for which every search finishes and both
models can propagate the common paths. At the excluded settings
the four-sign completion is infeasible during the third-order
search or the subsequent comparison. This failure concerns
the approximate state, even when the physical check has positive
acceptance.

\paragraph{Greedy selection.}
For the one- and two-step strategies in Fig.~\panelref{fig:comparison}{b},
we propagate the full graph-basis distribution through each
candidate check or ordered pair of checks. We take the
lexicographically first candidate within $10^{-14}$ of the
maximum conditional fidelity at the corresponding depth.
After the first check of a pair passes, we use its conditional
state to reconsider all remaining checks, including the
second member of the pair. If only one check remains, we
apply it directly.

\subsection{Evaluating large graphs with shared fault records}
\label{app:large-evaluation}

We evaluate $\Fcond(\pi)$ independently of the tree score
$\widehat F_{\mathcal T}$ used in the search.
For each of $N$ independent fault records $\omega_\ell$,
Eq.~\eqref{eq:compatible-label} identifies the unique input
$\bm s_{\rm in}^\pi(\omega_\ell)$ that passes and its output
$\bm s_{\rm out}^\pi(\omega_\ell)$. We average over the input
distribution exactly by weighting each record by the probability
of its accepted input. For the isotropic target of
Eq.~\eqref{eq:target-isotropic}, this probability is $F_0$ for
the ideal input and $b$ otherwise. Equations~\eqref{eq:record-acceptance}
and \eqref{eq:record-success} give the estimators
\begin{equation}
 \widehat P_{\rm acc}=\frac{1}{N}\sum_{\ell=1}^N p_0(\bm s_{\rm in}^\pi(\omega_\ell)),\qquad
 \widehat J=\frac{1}{N}\sum_{\ell:\,\bm s_{\rm out}^\pi(\omega_\ell)=\bm0}
       p_0(\bm s_{\rm in}^\pi(\omega_\ell)),\qquad
 \widehat F_{\rm cond}=\frac{\widehat J}{\widehat P_{\rm acc}}.
 \label{eq:record-estimator}
\end{equation}
The sample means $\widehat J$ and $\widehat P_{\rm acc}$ are unbiased
estimates of $J(\pi)$ and $\Pacc(\pi)$, respectively. Their ratio is
consistent for positive acceptance. Since the fault distribution
is independent of the order of the checks, we can compare sequences
on the same records even when they accept different input labels.

\paragraph{Connectivity.}
For the graphs in Table~\ref{tab:large-sequences},
number the $6\times6$ square by rows from
the upper left. Of the six edges between columns 3 and 4,
the bridge retains only $(15,16)$. For each of ten independent
rewirings we start from the open square and attempt 3600
edge exchanges. We draw two distinct edges uniformly and
choose either cross-pairing of their endpoints with equal
probability. We leave the graph unchanged if the endpoints
are not all distinct, an edge would be duplicated or the
graph would disconnect. These exchanges preserve the degree
of each labeled vertex and hence the star size at each site.

\paragraph{Sampling and uncertainty.}
We use a preliminary scan to identify a setting where the
choice of sequence can determine whether the pass purifies.
For each graph we keep the sequence chosen by PairMoment
and the 128 uniform random permutations from the scan.
We evaluate all 129 sequences on the same $N=2^{25}$ fresh
fault records, divided into 64 batches of $2^{19}$ records.
Let $\widehat P_j$ and $\widehat J_j$ be the estimates of
$\Pacc(\pi)$ and $J(\pi)$ from batch $j$ alone. Linearizing
the ratio in Eq.~\eqref{eq:record-estimator} gives the batch
fluctuation $\Delta_j=(\widehat J_j-\widehat F_{\rm cond}\widehat P_j)/
\widehat P_{\rm acc}$. For each selected sequence the estimated
standard error is the sample standard deviation of $\Delta_j$
divided by $\sqrt{64}$. For the mean over the ten rewired
graphs we sum the estimated variances and divide by $10^2$.
The Monte Carlo standard errors of the PairMoment entries
in Table~\ref{tab:large-sequences} are below $0.07$ percentage
points.

\section{Acceptance, auxiliary qubit consumption, and reversal}
\label{app:resources}

The probability of reaching each check determines its contribution
to the mean auxiliary qubit cost. We first derive this cost for
repeated attempts and then show how the probability of passing
all checks can distinguish a sequence from its reverse.

\subsection{Counting auxiliary qubits}
\label{app:acceptance}

Each attempt stops at the first failed check. For a fixed
sequence $\pi=(v_1,\ldots,v_n)$ write $\Pacc^{(t)}$
for the probability of passing the first $t$ checks, with
$\Pacc^{(0)}=1$ and $\Pacc^{(n)}=\Pacc(\pi)$. We draw the $m_{v_t}$-qubit star
at $v_t$ only if we reach that check. The expected auxiliary
qubit count per attempt is $Q_{\rm att}=\sum_{t=1}^n m_{v_t}\Pacc^{(t-1)}$.
With independent attempts, the mean number $Q_{\rm acc}$ of auxiliary
qubits per accepted output satisfies
$Q_{\rm acc}=Q_{\rm att}+[1-\Pacc(\pi)]Q_{\rm acc}$. Thus
\begin{equation}
 Q_{\rm acc}=\frac{Q_{\rm att}}{\Pacc(\pi)}
 =\frac{\sum_{t=1}^n m_{v_t}\Pacc^{(t-1)}}{\Pacc(\pi)}.
 \label{eq:retry-cost}
\end{equation}
We count the qubits in each auxiliary state when it is used,
excluding the cost of preparing and distributing that state.

\paragraph{Uniform random selection.}
In Fig.~\panelref{fig:comparison}{b} and Table~\ref{tab:resources},
the parties draw a new sequence on each attempt.
We therefore average the numerator and
denominator of Eq.~\eqref{eq:retry-cost} separately over sequences.
In Table~\ref{tab:large-sequences} we estimate the conditional
fidelity of each sampled sequence individually.

To compute both the fidelity and the cost, let $\bar{\bm z}_S$ be the
unnormalized state averaged over all permutations of $S\subseteq V$.
Conditioning on the last vertex gives
\begin{equation}
 \bar{\bm z}_\varnothing=\bm p_0,\qquad
 \bar{\bm z}_S=\frac{1}{|S|}\sum_{v\in S} A_v\bar{\bm z}_{S\setminus\{v\}}
 \quad (S\ne\varnothing).
\end{equation}
The total mass $\bm1^\top\bar{\bm z}_V$ gives the mean acceptance probability.
For random selection we apply the purification criterion
to the fidelity of the accepted ensemble,
$\bar z_V(\bm0)/(\bm1^\top\bar{\bm z}_V)$.
A set $S$ of size $k<n$ occurs as the first $k$ vertices with probability
$1/\binom nk$. Its contribution to the mean auxiliary qubit count per attempt is
this probability times the mass of $\bar{\bm z}_S$ times the average star size
over the remaining vertices.

\paragraph{Averaging over settings.}
For each graph in Table~\ref{tab:resources}, we evaluate
Eq.~\eqref{eq:retry-cost} at each retained setting and then
average $\Fcond$, $\Pacc$ and $Q_{\rm acc}$ separately with equal weights.

We can separate accepted targets into ideal and erroneous
outputs using their joint probabilities per attempt,
$J=\Pacc\Fcond$ and $\Pacc-J$. On the repeater, the mean of
$J$ rounds to $0.3049$ for both PairMoment and random selection.

\subsection{Choosing between a sequence and its reverse}
\label{app:reversal-test}

Under the hardware model of Sec.~\ref{sec:noisy-transitions},
each accepted check map is symmetric in the graph basis.
Transposing the map for a complete pass therefore reverses
the order of its checks.

\begin{proposition}[Reversal]
\label{prop:fidelity-reversal}
Let $\bar\pi=(v_n,\ldots,v_1)$ be the reverse of a complete
pass $\pi=(v_1,\ldots,v_n)$. Assume independently prepared
graph-diagonal auxiliary states and the hardware model of
Sec.~\ref{sec:noisy-transitions}. Suppose that reversing the
sequence leaves the distribution of the auxiliary label and
hardware faults unchanged for each check. For an isotropic
target let $\kappa_0=F_0-b$ be the parity bias of any nonempty
subset of target bits, with $b$ as in Eq.~\eqref{eq:target-isotropic}. Whenever both
acceptance probabilities are positive,
\begin{equation}
 \Pacc(\pi)[b+\kappa_0\Fcond(\pi)]
 =\Pacc(\bar\pi)[b+\kappa_0\Fcond(\bar\pi)] .
 \label{eq:reversal-law}
\end{equation}
For $2^{-n}<F_0<1$, the direction with lower acceptance
probability has higher conditional fidelity, with equal
fidelities at equal acceptance.
\end{proposition}

\begin{proof}
By Eq.~\eqref{eq:accepted-operator}, the entry
$A_v(\bm s\xor\bm\delta,\bm s)$ is $\mathcal K_v(\bm\delta,s_v)$.
Interchanging its two labels changes the tested bit by $(\bm\delta)_v$.
Thus $A_v=A_v^\top$ if and only if
$\mathcal K_v(\bm\delta,c)=\mathcal K_v(\bm\delta,c\xor(\bm\delta)_v)$
for every shift and bit.

For $(\bm\delta)_v=1$ some gate must have a nonidentity Pauli on
the target, since an error in the auxiliary state can flip only the
neighboring target signs. Condition on the target Paulis and the
auxiliary label, which together fix $\bm\delta$. At any such gate, Eq.~\eqref{eq:gate-pauli-model}
assigns equal conditional probability to all four auxiliary Paulis.
Two commute with the readout and two anticommute. This independent
fair parity flip makes both tested bits equally likely, even
after averaging over records with the same shift. Consequently
$A_v=A_v^\top$ for every check. Transposing their product
reverses the order, $A_\pi^\top=A_{\bar\pi}$, and hence
\begin{equation}
 \bm p_0^\top A_\pi\bm p_0=\bm p_0^\top A_{\bar\pi}\bm p_0 .
 \label{eq:overlap-reversal}
\end{equation}
For an isotropic input, substitute $\bm p_0=b\bm1+\kappa_0\bm e_{\bm0}$
in the left factor on each side, with $\bm e_{\bm0}$ concentrated
on the ideal label. Equation~\eqref{eq:pass-propagation} then
gives Eq.~\eqref{eq:reversal-law}. For $2^{-n}<F_0<1$ both
brackets are positive and strictly increasing in fidelity.
\end{proof}

For sequences unrelated by reversal, acceptance probabilities
alone generally do not determine which sequence yields higher
fidelity.

\paragraph{Role of the gate symmetry.}
A biased fault can break the reversal law. On a single edge,
take an isotropic target with $F_0=4/5$, ideal auxiliary states
and otherwise perfect hardware. After the center CNOT of check 1,
apply $Y$ to the target and $Z$ to the auxiliary qubit with
probability $1/10$. This fault reverses the measured parity
and flips both target signs. In vertex order, the accepted
input and output on the fault branch are $11\to00$ for $(1,2)$
and $10\to01$ for $(2,1)$. Without the fault only $00$ passes.
The two sequences have equal acceptance $109/150$ and different
output fidelities, $1$ and $108/109$.

\paragraph{Effect on accepted outputs.}
For $2^{-n}<F_0<1$, suppose $\Delta P=\Pacc(\bar\pi)-\Pacc(\pi)>0$.
Under Proposition~\ref{prop:fidelity-reversal}, substituting
$J(\pi)=\Pacc(\pi)\Fcond(\pi)$ into Eq.~\eqref{eq:reversal-law}
gives $J(\pi)-J(\bar\pi)=(b/\kappa_0)\Delta P$. Per attempt, choosing
$\pi$ therefore increases the probability of an accepted ideal
output by $(b/\kappa_0)\Delta P$ and decreases that of an accepted
erroneous output by $(1+b/\kappa_0)\Delta P$. At fixed $F_0$,
$b/\kappa_0=(1-F_0)/(2^nF_0-1)$ decreases exponentially with $n$.
On large graphs the gain in conditional fidelity comes mainly
from rejecting erroneous outputs.

\end{document}